\documentclass[a4paper, 11pt]{article}

\usepackage[font={small,it}]{caption}
\usepackage{graphicx}
\usepackage{mathtools}
\usepackage{xcolor}
\usepackage{slashed}
\usepackage{amssymb }
\usepackage{latexsym}
\usepackage{float}
\usepackage{braket}
\usepackage{wrapfig}
\usepackage{tabularx}
\usepackage{textgreek}
\usepackage{verbatim}
\usepackage{physics}
\usepackage{subfigure}
\usepackage[utf8]{inputenc}
\usepackage{geometry}
\definecolor{MyDarkBlue}{rgb}{0.15,0.15,0.45}
\usepackage[linktocpage=true]{hyperref}
\hypersetup{
colorlinks=true,
citecolor=MyDarkBlue,
linkcolor=MyDarkBlue,
urlcolor=MyDarkBlue,
}

\usepackage[numbers,sort&compress]{natbib}

\date{}

\begin{document}
\def\thefootnote{\fnsymbol{footnote}}
\begin{center}

{\LARGE
\textbf{Matching Inflationary Correlators across Nonlinear Metric Parametrizations}
\par}

\vspace{0.5cm}

{\large
Giordano Cintia\footnote{giordano.cintia@univ-amu.fr}
\par}

\vspace{0.5cm}

{\small
\textit{Aix Marseille Universit\'e, Universit\'e de Toulon, CNRS, CPT, Marseille, France}
\par}

\vspace{0.2cm}

\end{center}

\vspace{.6cm}

\hrule
\begin{abstract}
We show that the invariance of a class of inflationary correlators under nonlinear reparametrizations of metric fluctuations becomes manifest only when gravitational backreaction is consistently included. To demonstrate this, we introduce a family of nonlinear metric parametrizations labeled by an arbitrary parameter $b$ and explicitly verify the $b$-independence of specific one-loop contributions to matter and graviton correlators. For a massless spectator scalar in de Sitter space, we compute the infrared logarithms generated by graviton loops in its momentum-space two-point function. The leading late-time logarithm cancels for arbitrary $b$, even when backreaction is neglected, extending the cancellation previously found for $b=1/2$. The $b$-dependence of the subleading logarithms cancels only after the corresponding background correction is included. In graviton correlators, we show that the scalar one-loop contribution to any quadratic correlator is likewise independent of $b$. Finally, when the expansion of metric fluctuations is organized around the classical scale factor, we show that different parametrizations can be matched through a $b$-dependent time reparametrization, provided backreaction is encoded in the background lapse.

\end{abstract}

\vspace{0.3cm}
\noindent
\hrule
\def\thefootnote{\arabic{footnote}}
\setcounter{footnote}{0}
\newpage
\section{Introduction}

Standard inflationary correlators are commonly computed in the
rigid-background approximation, in which quantum fluctuations propagate on a
prescribed classical FLRW geometry. In natural units, this approximation is
formally obtained by taking $H/M_{\mathrm{pl}}\to 0$, while keeping the
classical Hubble parameter $H$ fixed. 
At finite $H/M_{\mathrm{pl}}$, the coupling of the metric to matter
and to itself affects correlation functions in two complementary
ways. First, it generates the familiar graviton-mediated loop
corrections. Second, the same fluctuations backreact on the geometry,
shifting its expansion rate away from the classical value $H$.

Depending on its nature and the regime considered, backreaction can either alter the time evolution of the background or be absorbed into a redefinition of the background parameters. An example of this first scenario is the backreaction of fluctuations on the inflaton dynamics in and beyond the standard slow-roll regime; see Refs.~\cite{Boyanovsky:2005px,Boyanovsky:2005sh,
Anber:2009ua,Barnaby:2011qe,Cheng:2021lif,
Caravano:2022epk,Caravano:2024tlp,Caravano:2024moy,
Inomata:2025bqw,Fang:2025vhi,Braglia:2026fzp}.\footnote{For related studies of quantum corrections to inflationary fluctuations
and their correlators, see Refs.~\cite{Boyanovsky:2004ph,Kristiano:2022maq,Franciolini:2023agm,Fumagalli:2023zzl,Fumagalli:2024jzz, Inomata:2025pqa,
Braglia:2025cee,Braglia:2025qrb}.} By contrast, gravitational backreaction on the geometry in the exact de Sitter limit falls into the second category, since, at least at one loop, it preserves the de Sitter form and merely renormalizes the expansion rate~\cite{Tsamis:1996qm, Cintia:2026qds, Janssen:2008dw, Miao:2017vly}. However, this does not mean that it can be
discarded from the outset. In this work, we show that gravitational loop corrections and
the induced shift in the expansion rate must both be included
to establish the independence of matter correlators and certain
corrections to tensor correlators from the way metric fluctuations
are parametrized.
We study this invariance for different correlation functions using
a family of metric fluctuation parametrizations labeled by an
arbitrary parameter $b$. 

In particular, we will discuss the parametrization independence of
the momentum-space two-point function of a scalar field $\psi$,
focusing on its \emph{infrared-divergent part}. Quantum field theory in exact de Sitter backgrounds can suffer
from infrared divergences. The two-point function of a massless scalar field on such a background is not
de Sitter-invariant~\cite{Allen:1985ux} and contains the following equal-time infrared contribution
\begin{equation}
    \langle \psi(x)\psi(y)\rangle_\text{tree}=-\frac{H^2}{4\pi^2}\log\frac{|\vec{x}-\vec{y}|}{L}
\end{equation}
at tree level,
where $L$ is an infrared scale. These divergences are particularly important because, in some models, they
may induce the breakdown of the perturbative semiclassical description~\cite{Burgess:2010dd}. This can happen if, for example, loop corrections generate
higher powers of these logarithms and give rise to secular growth, as in the case of massless scalar fields with a quartic contact potential. In that case, resummation techniques, including stochastic
approaches~\cite{Starobinsky:1986fx,Starobinsky:1994bd}
and field-theoretic methods~\cite{Gorbenko:2019rza,Baumgart:2019clc},
are needed to control the secular growth.

It was shown in Ref.~\cite{Giddings:2010nc}, however, that when gravitational interactions are taken into account at one loop, the momentum-space contributions that would give rise to a square of the logarithm in the position-space correlator cancel. Thus, no higher powers of the logarithm are generated, and gravity does not lead to a breakdown of perturbation theory for this specific correlator at this order. That analysis, however, was performed for a specific value of
the parametrization parameter $b=1/2$ that we will introduce below, without
including the corresponding backreaction on the geometry.
It therefore remains unclear whether the cancellation persists
for other values of $b$ or is specific to the chosen parametrization. 
In this work, we establish the robustness of this cancellation
under changes of parametrization: we will demonstrate that the leading late-time logarithm cancels
for arbitrary $b$, even without including backreaction, whereas
the subleading logarithmic terms become $b$-independent only
when the corresponding background correction is taken into account.

 This work is organized as follows. In Section~2, we construct an interaction-picture expansion organized around the one-point function of the metric, with gravitational backreaction incorporated through a background variable. This variable is determined from the expectation values of the Hamiltonian constraint and the equation of motion for the induced spatial metric. Metric fluctuations are then introduced through a nonlinear parametrization that depends on an arbitrary parameter $b$.  In Section~3, we show $b$-independence at one loop in three specific cases. We consider the metric one-point function, the infrared logarithms generated by graviton loops in the momentum-space scalar two-point function, and the scalar-loop corrections to graviton two-point functions.  In Section~4,
we discuss how different parametrizations are matched when the expansion
is organized around the classical scale factor. Finally, in Section~5,
we summarize our results and discuss their implications.

\textbf{Conventions:} We work in natural units, $\hbar=c=1$, and set $M_{\rm pl}^{-2}=8\pi G_N=1$ unless otherwise specified. We adopt the mostly-plus signature $(-,+,+,+)$. We denote the classical scale factor by $a(t)$ and use $e^{\rho_b(t)}$ for the background factor in the parametrization of the spatial metric, through which we incorporate gravitational backreaction. Throughout, we omit hats on operators. Unless their arguments are shown explicitly, fields appearing in a composite operator are evaluated at the same spacetime point $(\vec{x},t)$.

\section{The Setup and the \textit{b}-parametrization}
We consider a massless scalar field $\psi(x)$ minimally coupled to gravity and write the spacetime metric in ADM form. The corresponding line element reads
\begin{equation}
    {\rm d}s^2=-(N^2-N_iN^i){\rm d}t^2+2 N_i {\rm d}x^i {\rm d}t+h_{ij}{\rm d}x^i {\rm d}x^j~,
\end{equation}
where $N$ is the lapse function, $N^i$ the shift vector, and $h_{ij}$ the induced spatial metric. In these variables, the action reads
\begin{equation}
S=\frac{1}{2}\int {\rm d}^4x \sqrt{h}\left\{N{R}^{(3)}+\frac{1}{N}\left(E_{ij}E^{ij}-E^2\right)+\frac{1}{N}\left(\dot{\psi}-N^i\partial_i\psi\right)^2-Nh^{ij}\partial_i\psi\partial_j\psi- 2N{\Lambda_\text{cc}} \right\}~,
\label{eq:ADMaction}
\end{equation}
where
\begin{equation}
E_{ij}
=\frac{1}{2}\left(
\dot{h}_{ij}-\nabla_i N_j-\nabla_j N_i
\right)~,
\end{equation}
with $N_i=h_{ij}N^j$ and $\nabla_i$ denoting the covariant
derivative associated with the spatial metric $h_{ij}$.

Following Ref.~\cite{Cintia:2026qds}, we expand the induced spatial metric around
a quantum-corrected background. This time, however, we allow
the parametrization to depend on an \emph{arbitrary} parameter $b$ modulating an additional nonlinear part:
\begin{equation}
h_{ij}
=
e^{2\rho_b(t)}
\left(
\delta_{ij}
+\gamma_{ij}
+b\,\gamma_{im}\gamma_{mj}
\right)~.
\label{eq:parametrizatinb}
\end{equation}
The gauge fixing is imposed by requiring
\begin{equation}
    \gamma^{i}_i=\partial_i\gamma_{ij}=0,\qquad \langle N\rangle=1, \qquad
\langle N^i\rangle=0~.
\label{eq:GF}
\end{equation}
The conditions on the background values of the lapse and shift
fix the background gauge freedom independently of $b$ and place
the quantum-corrected geometry in the cosmic-time slicing
for every parametrization in the family. For fluctuations, we impose the transverse-traceless gauge on the linearized
graviton field\footnote{Here, ``linearized'' refers to the field
entering the metric parametrization at first order, not to a
free-field approximation. The field $\gamma_{ij}$ is interacting
and should be distinguished from the interaction-picture field
$\gamma^I_{ij}$ introduced below.}. This generalized parametrization includes familiar choices, such as the linear
parametrization for $b=0$ and the exponential parametrization
truncated at quadratic order for $b=1/2$.

Rather than expanding around a prescribed classical geometry, we
introduce the background variable $\rho_b(t)$, which will be determined later from the expectation values of the Hamiltonian constraint and the equation of motion for the induced spatial metric, as in
Ref.~\cite{Cintia:2026qds}. In this way, gravitational backreaction
is included in the background of the perturbative expansion from the
outset. We can already see, however, that $\rho_b(t)$ must depend on
the parametrization. The metric one-point function must describe
the same geometry for every value of $b$, whereas the quadratic
graviton term in Eq.~\eqref{eq:parametrizatinb} introduces an
explicit $b$-dependence into this expectation value. This dependence
must therefore be compensated by that of $\rho_b(t)$.
The same expression also shows that $b=0$ is special: in this case,
$e^{\rho_b(t)}$ directly defines the scale factor extracted from
the metric one-point function, while for $b\neq0$ nonlinear
graviton terms also contribute, and this identification no longer holds.

By expanding the action~\eqref{eq:ADMaction} using the parametrization~\eqref{eq:parametrizatinb}, we can build an interaction-picture perturbative expansion. As shown in Appendix~\ref{AppA}, we identify the following free Hamiltonian
\begin{flalign}
{H}_0
=\frac{1}{2}\int {\rm d}^3x \,e^{3\rho_b}\bigg\{&
\dot{\psi}^2+
e^{-2\rho_b}
\partial_k\psi\,\partial^k\psi+\frac{1}{4}{\dot{\gamma}}_{ij}\dot{\gamma}^{ij}+
\frac{1}{4}e^{-2\rho_b}
\partial_k\gamma_{ij}\,\partial^k\gamma^{ij}
\bigg\}
\label{eq:scalar-Hamiltonian}
\end{flalign}
and the relevant interaction Hamiltonian 
\begin{align}
H_2
&=
\frac{1-2b}{4}\int {\rm d}^3x\,e^{3\rho_b}
\left(
3\dot{\rho}_b^{\,2}
+2\ddot{\rho}_b
-\Lambda_{\rm cc}
\right)
\gamma_{ij}\gamma^{ij},
\label{eq:H2}\\
H_3
&=
-\frac{1}{2}\int {\rm d}^3x\,e^{\rho_b}
\gamma^{ij}\partial_i\psi\,\partial_j\psi,
\label{eq:intH3}\\
H_4
&=
\frac{1}{2}\int {\rm d}^3x\,e^{3\rho_b}
\bigg[
(1-b)e^{-2\rho_b}
\gamma^{im}\gamma^{mj}
\partial_i\psi\,\partial_j\psi
\nonumber\\
&\hspace{7em}
+\frac{1-2b}{4}\,
\gamma_{ij}\gamma^{ij}
\left(
\dot{\psi}^{\,2}
-e^{-2\rho_b}\partial_k\psi\,\partial^k\psi
\right)
\bigg].
\label{eq:intH4}
\end{align}
The fields entering the above Hamiltonians are in the interaction picture. In what follows, we omit any subscripts distinguishing these operators from their Heisenberg-picture counterparts, as the intended picture will be clear from context.
Moreover, we omit vertices involving the lapse and shift perturbations, whose
induced interactions generate no infrared-divergent contribution
to the scalar power spectrum at one loop, as shown in
Appendix~\ref{AppA}, as well as no corrections to graviton two-point functions.

The free Hamiltonian $H_0$ resembles the standard one obtained from a semiclassical expansion around the classical scale factor. The main difference is that in this case the scale factor is determined by $\rho_b$, which resums the backreaction into the free mode functions. Moreover,
although quadratic in the fluctuations, $H_2$ is included in the
interaction Hamiltonian because its coefficient starts at one-loop
order. Indeed, it vanishes at tree level, where
$3\dot{\rho}_b^2=\Lambda_{\rm cc}$ and $\ddot{\rho}_b=0$, but can
be nonzero for $b\neq1/2$ once quantum corrections are included.
This operator has the form of a graviton mass term, but its
contribution must be combined with those of $H_3$ and $H_4$ to
determine whether the graviton remains gapless.
 We examine its contribution to the graviton two-point function in Section~\ref{sect:tensor}.
\subsection{Defining \textit{b}-dependent mode functions}

The free Hamiltonian~\eqref{eq:scalar-Hamiltonian} determines the interaction-picture mode expansions~\cite{Giddings:2010nc}. We introduce the following ladder expansions for the scalar and graviton fields
\begin{flalign}
&
\label{eq:psimode}
{\psi}(x,t)=\int\frac{{\rm d}^3k}{(2\pi)^{3/2}}\left(b_k \psi_k e^{i \vec{k}\cdot \vec{x}}+b_k^\dag \psi_k^* e^{-i \vec{k}\cdot \vec{x}}\right)~,\\  &
\label{eq:gammamode}{\gamma}_{ij}(x,t)=\sqrt{2}\sum_{s=+,\times}  \int\frac{{\rm d}^3k}{(2\pi)^{3/2}}\left(c^s_k \epsilon_{ij}^s \gamma_k e^{i \vec{k}\cdot \vec{x}}+{c^s_k}^\dag {\epsilon^*_{ij}}^s \gamma_k^* e^{-i \vec{k}\cdot \vec{x}}\right)~.
\end{flalign}
Here, we introduced the ladder operators of the scalar field, satisfying $[b_{{k}},b_{{k}'}^\dagger]=\delta^{(3)}({k}-{k}')$, and their analogues for the graviton polarizations, satisfying $[c_{{k}}^s,{c_{{k}'}^{s'}}^\dagger]=\delta_{ss'}\delta^{(3)}({k}-{k}')$.
Moreover, we introduced the polarization tensor $\epsilon_{ij}$ that satisfies $\epsilon_{ii}=k^i\epsilon_{ij}=0$ and $\epsilon_{ij}^{s}\epsilon_{ij}^{s'}=2\delta_{ss'}$.

Assuming for now that $\dot{\rho}_b$ is constant, we solve for the
mode functions with Bunch--Davies initial conditions and obtain
\begin{equation}
\psi_k=\gamma_k=-\frac{i \dot{\rho}_b e^{-i k\tau_b}}{\sqrt{2 k^3}}\left(1+i k \tau_b\right).
\label{bunch}
\end{equation}
However, compared to the standard mode decomposition, here the conformal time $\tau_b$ is defined by the condition
\begin{equation}
   {\rm d}\tau_b={e^{-\rho_b}} {\rm d} t~.
\label{eq:conformal}
\end{equation}
 This de Sitter form will be verified below by explicitly determining
$\rho_b$.

The $b$-dependence of $\tau_b$ and $\dot{\rho}_b$ will compensate
that of the loop corrections, making the full correlation function
$b$-independent. Neglecting backreaction amounts to replacing
$e^{\rho_b(t)}$ and $\dot{\rho}_b$ by their classical values,
$a(t)$ and $H$, thereby discarding the induced $b$-dependence
of both conformal time and the mode amplitudes.

\subsection{Determining the background variable }
We now
need to provide a self-consistent derivation of the background variable $\rho_b(t)$. Following
Ref.~\cite{Cintia:2026qds}, we do so by considering the expectation
value of the Hamiltonian constraint together with that of the
evolution equation for the spatial metric.

Varying Eq.~\eqref{eq:ADMaction} with respect to $N$ gives the
Hamiltonian constraint, while variation with respect to $h_{ij}$
gives the spatial Einstein equation. Writing the latter in
trace-reversed form, we have
\begin{flalign}
&R^{(3)}
-N^{-2}\left(E_{ij}E^{ij}-E^2\right)
-N^{-2}\left(\dot{\psi}-N^i\partial_i\psi\right)^2
-h^{ij}\partial_i\psi\,\partial_j\psi
-2\Lambda_{\rm cc}=0~.
\label{eq:H} \\
&\ddot{h}_{ij}+\frac{1}{2}\dot{h}_{km}h^{km}\dot{h}_{ij}-\dot{h}_{ik}h^{km}\dot{h}_{mj}+2N^2R^{(3)}_{ij}=2N^2{\Lambda_\text{cc}} h_{ij}+2N^2\partial_i\psi\partial_j\psi
\label{hikeq}
\end{flalign}
In the second equation, we have omitted terms involving the shift
or derivatives of the lapse. The reason is that, once integrated out, both lapse and shift perturbations
become composite operators, quadratic in the fluctuations, as discussed in Appendix~\ref{AppA}. However, they will contribute to the above equations only through quartic operators~\cite{Cintia:2026qds}. Hence, they will only generate two-loop corrections to the background.

We insert the parametrization~\eqref{eq:parametrizatinb} into
both equations and take their expectation values, tracing
Eq.~\eqref{hikeq} with $h^{ij}$ before taking the average.
Using the background gauge conditions~\eqref{eq:GF} and imposing the \emph{tadpole conditions} $\langle\psi\rangle=0$ and $\langle\gamma_{ij}\rangle=0$, we obtain the first and second Friedmann equations at one loop:
\begin{align}
&\dot{\rho}_b^2
=\frac{\Lambda_{\rm cc}}{3}
+\frac{1}{6}\left\langle
\dot{\psi}^2+a^{-2}\partial_i\psi\,\partial^i\psi
\right\rangle+\frac{1}{24}\left\langle
\dot{\gamma}_{ij}\dot{\gamma}^{ij}
+a^{-2}\partial_k\gamma_{ij}\partial^k\gamma^{ij}
+4H(1-2b)\partial_t
\left(\gamma_{ij}\gamma^{ij}\right)
\right\rangle.
\label{eq:rhob}
\\
&\ddot\rho_b+3\dot\rho_b^{\,2}
=\Lambda_{\rm cc}
+\frac{1}{3a^2}\left\langle\partial_i\psi\,\partial^i\psi\right\rangle
+\frac{1}{12a^2}
\left\langle\partial_k\gamma_{ij}\partial^k\gamma^{ij}\right\rangle+\frac{1-2b}{12}
\left\langle
\partial_t^2(\gamma_{ij}\gamma^{ij})
+6H\,\partial_t(\gamma_{ij}\gamma^{ij})
\right\rangle.
\label{eq:secondFr}
\end{align}
Since the correlators on the right-hand sides already contribute
at one loop, we evaluate them at tree level on the classical
de Sitter background, setting $e^{\rho_b}=a(t)$ and $\dot{\rho}_b=H$
there. At this order, the correlators are the same for every value
of $b$. Hence, the two sources depend on the parametrization only through the factor $(1-2b)$.

Using the mode decompositions~\eqref{eq:psimode}
and~\eqref{eq:gammamode}, we evaluate the correlators with
a fixed physical ultraviolet cutoff $\Lambda_{\rm UV}$,
corresponding to the comoving bound
$\Lambda_c(\tau)=a(\tau)\Lambda_{\rm UV}$. We also use the convention that total time derivatives are taken outside the expectation value, so that the time dependence of the comoving cutoff is accounted for when taking the derivative.
The right-hand sides of Eqs.~\eqref{eq:rhob} and~\eqref{eq:secondFr} are then
time-independent at one loop. Consequently, $\dot{\rho}_b$
is constant, and integration gives
\begin{align}
\rho_b(t)&=\rho_b(0)+\dot{\rho}_b\,t~\nonumber\\&=\rho_{b=0}(0)+\dot{\rho}_{b=0}t
-\frac{b}{6}\bigl[
\langle\gamma_{ij}\gamma^{ij}\rangle_{t=0}
+t\partial_t\langle\gamma_{ij}\gamma^{ij}\rangle
\bigr],
\label{rho_b}
\end{align}
where the initial value is fixed by imposing
$\langle h_{ij}(0)\rangle=\delta_{ij}$. 
This is the background variable that must enter the computation
of correlators to establish their $b$-independence.
In the second line, we used Eq.~\eqref{eq:rhob} to express the
result for arbitrary $b$ in terms of that for $b=0$, which will
be useful below. Eq.~\eqref{rho_b} is one-loop exact.

Notice that the solution~\eqref{rho_b} obtained from the Hamiltonian constraint does not in general agree with the one obtained from the spatial evolution equation~\eqref{eq:secondFr} when the source terms are evaluated using a cutoff regulator. As shown in Ref.~\cite{Cintia:2026qds}, a cutoff on spatial momenta breaks covariance, so the unrenormalized quantum corrections need not satisfy the relation between the two background equations implied by the Bianchi identity. To restore consistency, one must include the contributions of a set of nongeometric counterterms in both equations.

However, an important point is that, if we restrict to the $b$-dependent corrections, these do satisfy the relation required by covariance. Indeed, if we take the $b$-dependent shift in $\rho_b$ from the second line of Eq.~\eqref{rho_b} and substitute it into Eqs.~\eqref{eq:rhob} and~\eqref{eq:secondFr}, its contribution to the left-hand side of each equation exactly matches the $b$-dependent part of the corresponding source. 
Hence, the mismatch between the two regulated background equations is independent of $b$ at one loop, even before renormalization. 
This implies that the counterterms can be chosen with parametrization-independent coefficients, since those determined for $b=0$ also restore the consistency of the one-loop background equations for arbitrary $b$.

\section{\textit{b}-independence of correlation functions}
\label{sect:3}

We now turn to checking the $b$-independence of
correlators.
Following Ref.~\cite{Adshead:2008gk}, the terms needed to evaluate
the expectation value of a composite operator
$\mathcal{O}(\vec{x},\vec{y},\tau_b)$ at the order considered here are
\begin{align}
\langle\mathcal O(\tau_b) \rangle&
=\langle\mathcal O(\tau_b)\rangle_0
-2\Im\int_{-\infty_+}^{\tau}d\tau_1\,
\left\langle[H_2(\tau_1)+H_4(\tau_1)]\mathcal O(\tau)\right\rangle
\nonumber\\
&+\int_{-\infty_+}^{\tau}\!\!\!\!\!\!d\tau_1
\int_{-\infty_-}^{\tau}\!\!\!\!\!\!d\tau_2\,
\left\langle H_3(\tau_1)\mathcal O(\tau)H_3(\tau_2)\right\rangle
-2\Re\int_{-\infty_+}^{\tau}\!\!\!\!d\tau_2
\int_{-\infty_+}^{\tau_2}\!\!\!\!d\tau_1\,
\left\langle H_3(\tau_1)H_3(\tau_2)\mathcal O(\tau)\right\rangle~,
\label{eq:Dyson2h}
\end{align}
where we have switched to conformal time\footnote{The Hamiltonians
generate evolution in conformal time and are related to their
cosmological-time counterparts by
$H^{(\tau_b)}(\tau_b)
=e^{\rho_b(t(\tau_b))}H^{(t)}(t(\tau_b))$.}.  The fields on the right-hand side are in the interaction picture,
while those on the left-hand side are in the Heisenberg picture.
Expectation values on the right-hand side are taken in the Gaussian
Bunch--Davies vacuum.
The time $\tau$ denotes conformal time defined using the classical
scale factor. Since the difference between $\tau_b$ and $\tau$
is itself a one-loop effect, it can be neglected in contributions
that are already of one-loop order. 

Before turning to the calculation, let us clarify in what sense we expect the correlators to be independent of $b$. As we discuss in Section~4, once gravitational backreaction is included, different parametrizations are equivalent \emph{up to a gauge transformation}. In our setup, however, the background conditions~\eqref{eq:GF} select the same cosmological-time slicing for every $b$. We can therefore compare the metric one-point function directly across parametrizations, without the need for this transformation. For the fluctuations, the situation is different. Imposing $\partial_i\gamma_{ij}=0$ for every $b$ gives the following $b$-dependent condition on the induced spatial metric,
\begin{equation}
\partial_i h_{ij}
= b\,e^{2\rho_b}\gamma_{im}\partial_i\gamma_{mj}.
\end{equation}
Its right-hand side has a vanishing expectation value by spatial isotropy, so that this $b$-dependent condition becomes compatible with the $b$-independent background choices~\eqref{eq:GF}. However, it can still produce a residual $b$-dependence inside higher-point functions.

Higher-point functions for different values of $b$ can be matched by a diffeomorphism that starts at quadratic order in the graviton field
\begin{equation}
x^\mu\to x^\mu+\xi^\mu(x),
\qquad \xi^\mu=\mathcal{O}^\mu(\gamma^2).
\end{equation}
The induced one-loop change in the scalar two-point function is 
\begin{align}
\delta_\xi\langle\psi(x,t)\psi(y,t)\rangle
= \langle\xi^\mu(\vec{x},t)\rangle_0
\partial_{x^\mu}\langle\psi(\vec{x},t)\psi(\vec{y},t)\rangle_0
+ \langle\xi^\mu(\vec{y},t)\rangle_0
\partial_{y^\mu}\langle\psi(\vec{x},t)\psi(\vec{y},t)\rangle_0
+\mathcal{O}(\hbar^3),
\end{align}
where the subscript $0$ denotes a correlation function evaluated in the Gaussian theory. The expectation value of the diffeomorphism parameter vanishes, $\langle\xi^\mu\rangle_0=0$. The spatial components vanish by isotropy, while the temporal component vanishes because the diffeomorphism preserves the one-point function of the spatial metric. The scalar two-point function is therefore invariant under this transformation at one loop, with the first possible effect of the remaining gauge mismatch arising at two loops. For the graviton two-point function, the restriction to scalar loops that we consider already excludes these contributions at the order considered\footnote{Once graviton loops are included, the fluctuation gauge mismatch can contribute to the tensor two-point function already at order $\hbar^2$. This is because the gravitons entering the diffeomorphism parameter can contract with the graviton fields in the operator insertions.}.

\subsection{One-point function of the spatial metric}

As a first check, we show that the one-point function of the spatial
metric is independent of $b$ at one loop. Taking the expectation
value of Eq.~\eqref{eq:parametrizatinb} and using spatial isotropy,
we obtain
\begin{align}
\langle h_{ij}\rangle
&=e^{2\rho_b}\delta_{ij}
\left(1+\frac{b}{3}\langle\gamma_{km}\gamma^{km}\rangle\right)
\nonumber\\
&\simeq e^{2\rho_{b=0}}\delta_{ij}
\left\{
1+\frac{b}{3}\left(
\langle\gamma_{km}\gamma^{km}\rangle
-t\,\partial_t\langle\gamma_{km}\gamma^{km}\rangle
-\langle\gamma_{km}\gamma^{km}\rangle_{t=0}
\right)
\right\}.
\label{backgroundhij}
\end{align}
In the second line, we expressed $\rho_b$ in terms of $\rho_{b=0}$ using the second line of Eq.~\eqref{rho_b}, and truncated at one loop.
In our expansion scheme, we evaluate the correlation functions on the
right-hand side at tree level, setting $\tau_b\simeq\tau$. In particular, the tree-level two-point function of the graviton at coincidence reads
\begin{equation}
    \langle \gamma_{ij}\gamma^{ij}\rangle =\frac{\Lambda_{\rm UV}^2}{\pi^2}+\frac{2H^2}{\pi^2}(\log(\Lambda_{\rm UV} L)+Ht)~.
    \label{eq:graviton2}
\end{equation}
Inserting it into Eq.~\eqref{backgroundhij}, we find
\begin{equation}
    \langle h_{ij}\rangle =e^{2\rho_{b=0}}\delta_{ij}~.
\end{equation}
Thus, for every value of $b$, the metric one-point function gives the same quantum-corrected scale factor, which is read off directly from $e^{\rho_{b=0}}$.

\subsection{Infrared-divergent loop corrections to the scalar two-point function}

We now compute the infrared-logarithmic part of the one-loop correction to the spectator scalar two-point function, in momentum space. The Dyson expansion~\eqref{eq:Dyson2h} gives two contributions, one from two insertions of $H_3$ and one from a single insertion of $H_4$. Both were computed in Ref.~\cite{Giddings:2010nc} for $b=1/2$. In that calculation, however, the loop integrals are implicitly regulated using a constant comoving UV cutoff. If we impose a constant cutoff on the physical momentum instead\footnote{This prescription makes the loop corrections to the power
spectrum freeze for superhorizon modes~\cite{Senatore:2009cf}, and allows the background equations~\eqref{eq:rhob}
and~\eqref{eq:secondFr} to be renormalized using counterterms with
time-independent coefficients~\cite{Cintia:2026qds}.}, the upper limit on the comoving loop momentum is $a(t_i)\Lambda_{\rm UV}$, where $t_i$ is the earliest interaction time. Exchanging the order of the time and momentum integrals then requires changing the integration limits as well.

In Appendix~\ref{AppB}, we use these integration limits to recompute
the contribution from the quartic Hamiltonian for arbitrary
$b$. Concerning the cubic correction, the
vertex is $b$-independent, and we use the infrared-divergent part
computed in Ref.~\cite{Giddings:2010nc}. We can use this result because, at finite external momentum
$q$, the coefficient of the infrared logarithm is independent of the UV-cutoff scale and hence is not affected by the prescription used to regulate the
momentum integrals in the ultraviolet.\footnote{Still, for compactness, we replace the
$\log(Lq)$ in the cubic term derived in Ref.~\cite{Giddings:2010nc} with $\log(L\Lambda_{\rm UV}a(\tau))$. This introduces a term proportional to
$\log(\Lambda_{\rm UV}a(\tau)/q)$, which is independent of $L$ and
lies beyond the infrared-logarithmic approximation adopted here.}

The result reads:
\begin{flalign}
  &\langle\psi(\vec{x},\tau)\psi(\vec{y},\tau)\rangle_{H_4}=
  -\int\frac{{\rm d}^3q}{(2\pi)^3}e^{i\vec{q}\cdot(\vec{x}-\vec{y})}\frac{H^4 \left(3+(4b-1)\tau^2 q^2\right)}{12 \pi ^2 q^3}\log (\Lambda_{\rm UV} L a(\tau))\label{eq:H4res}\\
  &\langle\psi(\vec{x},\tau)\psi(\vec{y},\tau)\rangle_{H_3}=\int\frac{{\rm d}^3q}{(2\pi)^3} e^{i\vec{q}\cdot(\vec{x}-\vec{y})}\frac{H^4 \left(5+\tau^2 q^2\right) }{20 \pi ^2 q^3}\log \left( \Lambda_{\rm UV} La(\tau)\right)
\end{flalign}

The leading late-time logarithms in the two contributions, which would generate a $\log^2$ term in the position-space two-point function, are each independent of $b$.
Summing over these contributions gives
\begin{equation}
    \langle\psi(\vec{x},\tau)\psi(\vec{y},\tau)\rangle=\int\frac{{\rm d}^3q}{(2\pi)^3}
    e^{i\vec{q}\cdot(\vec{x}-\vec{y})}
    \left[
    \frac{\dot{\rho}_b^2(1+q^2\tau_b^2)}{2q^3}
    +\frac{(2-5b)\tau^2H^4}{15\pi^2q}
    \log\!\left(\Lambda_{\rm UV} L a(\tau)\right)
    \right].
    \label{eq:b2point}
\end{equation}
Thus, the $q^{-3}$ infrared logarithm cancels whether or not gravitational backreaction is included.

This is not the case for the subleading $q^{-1}$ infrared logarithm,
whose coefficient depends on $b$. We now show that this dependence
cancels against that of the $q^{-1}$ part of the tree-level
correlator\footnote{The $q^{-3}$ part of the tree-level correlator
also depends on $b$ through $\dot{\rho}_b^2$. As follows from
Eq.~\eqref{rho_b}, this correction does not grow secularly.
Establishing its cancellation would require including the
infrared-finite terms omitted in our calculation.}.
To see this, we use Eqs.~\eqref{eq:conformal} and~\eqref{rho_b}
to express the coefficient of the tree-level $q^{-1}$ term in
terms of its value at $b=0$. At one loop, this gives
\begin{equation}
    \dot{\rho}_b^2\tau_b^2
    =
    \dot{\rho}_{b=0}^2\tau_{b=0}^2
    \left[
    1+\frac{b}{3H}\,
    \partial_t\langle\gamma_{ij}\gamma^{ij}\rangle
    \ln a(\tau)
    +\frac{b}{3}\,
    \langle\gamma_{ij}\gamma^{ij}\rangle_{t=0}
    \right].
\end{equation}
In the above, the logarithm in the initial-time correlator combines
with $\ln a(\tau)$ to reconstruct precisely $\log(\Lambda_{\rm UV}L
a(\tau))$. Retaining the
infrared-logarithmic terms, we therefore find
\begin{align}
\partial_b\langle\psi(\vec{x},\tau)\psi(\vec{y},\tau)\rangle_{L}
=&\int\frac{{\rm d}^3q}{(2\pi)^3}\,
e^{i\vec q\cdot(\vec x-\vec y)}
\frac{1}{2q}
\left[\partial_b\!\left(\dot{\rho}_b^2\tau_b^2\right)
-\frac{2H^4\tau^2}{3\pi^2}
\log\!\left(\Lambda_{\rm UV} L a(\tau)\right)
\right]_L
=0\,.
\end{align}
Thus, keeping the background at its classical value would miss
the $b$-dependence of the tree-level coefficient and leave the
$q^{-1}$ infrared logarithm with an apparent dependence on the
parametrization. We expect parametrization independence to extend
to the full correlator once the omitted contributions are included.

Notice that a related cancellation was found in Ref.~\cite{Kitamoto:2012zp}, where a shift of the background metric is introduced to compensate certain parametrization-dependent tadpoles in the effective equations of motion for matter fields. The authors' prescription is to choose the shift by requiring effective Lorentz invariance at subhorizon scales. In contrast, in our setup, the $b$-dependence of the background variable $\rho_b$ is built into the perturbative expansion from the outset.
\subsection{Scalar-loop corrections to the graviton two-point function}
\label{sect:tensor}

The $b$-independence of correlators applies to matter correlation functions. The same statement requires more care in the gravitational sector, where parametrization independence applies to correlators of the full metric variables $h_{ij}$, $N$, and $N^j$, but not necessarily to those of the linearized graviton field $\gamma_{ij}$.

To see this, let us expand the connected two-point function of the spatial metric up to the quartic order in the linearized graviton field
\begin{flalign}
    \langle h_{ij}(x)h_{kl}(y)\rangle-\langle h_{ij}\rangle\langle h_{kl}\rangle=&e^{4 \rho_b}\big(\langle\gamma_{ij}(x)\gamma_{kl}(y)\rangle+b\langle \gamma_{mi}(x)\gamma_{mj}(x)\gamma_{kl}(y)\rangle\nonumber\\&+b\langle \gamma_{ij}(x)\gamma_{km}(y)\gamma_{ml}(y)\rangle+b^2\langle \gamma_{im}(x)\gamma_{mj}(x)\gamma_{ks}(y)\gamma_{sl}(y)\rangle \nonumber\\&-b^2\langle \gamma_{im}\gamma_{mj}\rangle\langle \gamma_{ks}\gamma_{sl}\rangle\big)~.\label{eq:2ph}
\end{flalign}
When the spatial gauge conditions on $h_{ij}$ are matched in the sense of the introduction to this section, the left-hand side of Eq.~\eqref{eq:2ph} is independent of $b$ by construction. This is because $h_{ij}$ is the original spatial metric operator, and $b$ only labels how it is expressed in terms of $\rho_b$ and $\gamma_{ij}$. Since the cubic and quartic correlators on the right-hand side carry explicit $b$-dependent coefficients, the parametrization independence of the left-hand side does not, in general, imply that of the two-point function of $\gamma_{ij}$. 

However, if we evaluate the right-hand side using the
interaction-picture expansion~\eqref{eq:scalar-Hamiltonian}--\eqref{eq:intH4} and retain only mixed scalar--graviton
contributions at order $\hbar^2$, the cubic and quartic correlators vanish. The background factor $\rho_b(t)$ can likewise be restricted to the scalar-loop
contributions, which are independent of $b$ by
Eqs.~\eqref{eq:rhob} and~\eqref{eq:secondFr}.
Thus, in this sector and at this order, the right-hand side contains
no explicit $b$-dependent coefficients, so the $b$-independence of
the left-hand side implies that of the scalar-loop correction to
the linearized graviton two-point function.

To establish this result, we show that the $b$-dependent terms in the interaction Hamiltonian, Eqs.~\eqref{eq:H2}--\eqref{eq:intH4}, cancel in the scalar-loop contribution to the linearized graviton two-point function. This cancellation is important because $H_2$, taken in isolation, has the form of a graviton mass term. Its contribution must instead be combined with those of the cubic and quartic interactions to assess whether the graviton remains gapless\footnote{A similar mechanism preserves the gaplessness of phonons in relativistic superfluids when the fields are parametrized in a way that does not make shift symmetry manifest~\cite{Berezhiani:2025tkp}.}. 

By inspecting the interaction Hamiltonians and combining all the $b$-dependent terms, we find
\begin{equation}
\begin{aligned}
H_{\rm int}^{b}
&=-\frac{b}{2}\int {\rm d}^3x\,\biggl\{
e^{3\rho_b}\gamma_{ij}\gamma^{ij}
\biggl(3\dot{\rho}_b^2+2\ddot{\rho}_b-\Lambda_{\rm cc}
+\frac{1}{2}\dot{\psi}^2
-\frac{1}{2}e^{-2\rho_b}\partial_k\psi\,\partial^k\psi\biggr)
\\
&\hspace{6.5em}
+e^{\rho_b}\gamma^{im}\gamma^{mj}
\,\partial_i\psi\,\partial_j\psi
\biggr\}.
\end{aligned}
\end{equation}

Expressing $H_{\rm int}^{b}$ in conformal time and inserting it into the Dyson series of Eq.~\eqref{eq:Dyson2h}, we obtain the $b$-dependent part of the one-loop scalar corrections to quadratic graviton correlators. In this calculation, the two scalar fields in each bilinear are always contracted with one another. We can therefore replace the scalar bilinears in $H_{\rm int}^{b}$ by their coincident expectation values\footnote{Spatial isotropy gives $\langle\partial_i\psi\partial_j\psi\rangle=\frac{1}{3}\delta_{ij}\langle\partial_k\psi\partial^k\psi\rangle$.} and write the resulting effective Hamiltonian as
\begin{equation}
  H_\text{int}^b=-\frac{b}{2}\int {\rm d}^3x \,e^{3\rho_b}\left(3\dot{\rho}_b^2+2\ddot{\rho}_b-\Lambda_\text{cc}+\frac{1}{2}\langle\dot{\psi}^2\rangle-\frac{1}{6}e^{-2\rho_b}\langle\partial_k \psi \partial^k \psi\rangle\right)\gamma_{ij}\gamma^{ij}~.
  \label{eq:effectiveH}
\end{equation}
The coefficient in parentheses is a $c$-number and gives rise to the effective $b$-dependent mass term discussed above. To see why it vanishes, we take three times Eq.~\eqref{eq:rhob} minus twice Eq.~\eqref{eq:secondFr}, retaining only the scalar contributions to the background equations. This combination reproduces precisely the coefficient in parentheses, up to the overall sign. Thus, as expected, the $b$-dependent part of the effective interaction Hamiltonian vanishes once the scalar-loop correction to $\rho_b$ is included. Keeping $\rho_b$ fixed at its classical value would miss this cancellation.

Notice that we have used both Friedmann equations to show the cancellation. The reason is that, as discussed in Section~2.2, the solution obtained from one equation before renormalization does not in general solve the other. Once the counterterms are included in both the background equations and $H_2$, the relation implied by the Bianchi identity is restored. Thus, if we were to repeat the above calculation in the renormalized theory, it would be sufficient to determine $\rho_b$ from the Hamiltonian constraint alone.

Finally, for the scalar-loop correction to the graviton two-point function, we still need to consider the vertices generated by solving the constraints. These vertices are quartic in the dynamical fields and can therefore contribute at one loop through the first-order term in the Dyson series. In our expansion, however, all such mixed scalar--graviton contributions vanish. To see this, recall from Appendix~\ref{AppA} that the lapse and shift take the form
\begin{equation}
    N = 1+n_\gamma+n_\psi, \qquad N^j = n^j_\gamma+n^j_\psi~,
\end{equation}
where the subscripts indicate whether the corresponding composite operators are quadratic in $\gamma_{ij}$ or in $\psi$. The lapse and shift perturbations obtained by solving the constraint
equations have vanishing expectation values in each sector, consistent
with the background gauge conditions~\eqref{eq:GF}.

The relevant terms that these operators induce in the interaction Hamiltonian have the schematic form
\begin{equation}
  H_\text{int}\supset  \int {\rm d}^3 x \left\{ c_1 N^2+c_2 N^jN_j+c_3 N \mathcal{O}(\psi^2,\gamma^2)+c_4 N^j \mathcal{O}_j(\psi^2,\gamma^2)\right\}~,\label{eq:inducedH}
\end{equation}
where $c_i$ are some c-number coefficients, and $\mathcal{O}$ and $\mathcal{O}_j$ are operators that are either quadratic in $\psi$ or quadratic in $\gamma_{ij}$. By inspection of the action~\eqref{eq:constraintvert} in Appendix A, operators quadratic in $\psi$ satisfy $\langle \mathcal{O}(\psi^2)\rangle=\langle \mathcal{O}_j(\psi^2)\rangle=0$. 

Now, we investigate the corrections generated by this Hamiltonian. As an example, consider the mixed operator $2n_\psi n_\gamma$ from the quadratic lapse term. At first order in the Dyson series, its contribution is proportional to
\begin{align}
    &-2c_1\,\mathrm{Im}\int \mathrm{d}\tau\,\mathrm{d}^3z\,
    \big\langle 2n_\psi(\vec{z},\tau)n_\gamma(\vec{z},\tau)
    \gamma_{ij}(\vec{x},t)\gamma^{ij}(\vec{y},t)\big\rangle
    \nonumber\\
    &\qquad = -4c_1\,\mathrm{Im}\int \mathrm{d}\tau\,\mathrm{d}^3z\,
    \big\langle n_\psi(\vec{z},\tau)\big\rangle
    \big\langle n_\gamma(\vec{z},\tau)
    \gamma_{ij}(\vec{x},t)\gamma^{ij}(\vec{y},t)\big\rangle
    = 0~.
\end{align}
The same factorization applies to the other mixed terms in Eq.~\eqref{eq:inducedH}. Therefore, when the scalar fields enter through the constraint solution, their contraction gives $\langle n_\psi\rangle$ or $\langle n_\psi^j\rangle$. When they enter through the source multiplying the constrained variable, their contraction gives $\langle\mathcal{O}(\psi^2)\rangle$ or $\langle\mathcal{O}_j({\psi}^2)\rangle$. All four expectation values vanish, so the induced vertices give no scalar-loop correction to the graviton two-point function at this order.
\section{Expanding around the classical scale factor}
\label{sect:classical}
The calculation above illustrates the more general statement that certain correlation functions are independent of how metric fluctuations are parametrized. Making this equivalence manifest is nevertheless nontrivial. A nonlinear change of fluctuation variables redistributes contributions to $\langle h_{ij}\rangle$ between $\rho_b$ and correlators of $\gamma_{ij}$, as shown in Eq.~\eqref{backgroundhij}, while leaving the full metric one-point function unchanged. The underlying reason lies in the background gauge conditions~\eqref{eq:GF}, which ensure cosmological-time slicing for every value of $b$.

The situation is different when the metric operator is expanded around the classical scale factor,
\begin{equation}
h_{ij}=a^2(t)
\left(\delta_{ij}+\gamma_{ij}+b\gamma_{im}\gamma_{mj}\right),
\end{equation}
where $a(t)=e^{Ht}$ and $H^2=\Lambda_{\rm cc}/3$. This choice, together with the transverse-traceless conditions on $\gamma_{ij}$, removes the freedom to choose the expectation value of the lapse independently. It must instead be determined by the Hamiltonian constraint and generally differs from its classical value $\langle N\rangle_{\rm cl}=1$, as we show below. This occurs because the expansion imposes a $b$-dependent condition on the trace of the background metric, which at one loop reads
$a^2(t)(\delta_{ij}+b\langle\gamma_{im}\gamma_{mj}\rangle)$.
Different parametrizations therefore correspond to different background slicings, so correlators evaluated at the same coordinate time need not be $b$-independent. A suitable time reparametrization, together with matched initial conditions, removes this apparent dependence.

To see this dependence, we can redo the computation of the previous section with $\rho (t)$ replaced with  $\ln a(t)$. The conformal time is accordingly defined in terms of the classical scale factor.
A further difference is that the background lapse is determined by the Hamiltonian constraint~\cite{Cintia:2026qds}
\begin{align}
H^2\left(\langle N^2\rangle-1\right)
&+\frac{1}{6}
\left\langle
\dot{\psi}^2+a^{-2}\partial_i\psi\,\partial^i\psi
\right\rangle
\nonumber\\
&+\frac{1}{24}
\left\langle
\dot{\gamma}_{ij}\dot{\gamma}^{ij}
+a^{-2}\partial_k\gamma_{ij}\partial^k\gamma^{ij}
+4(1-2b)H\partial_t(\gamma_{ij}\gamma^{ij})
\right\rangle=0.
\end{align}
Expanding the lapse expectation value around its classical value, we obtain at one loop
\begin{equation}
\langle N\rangle=1+\delta N_b,
\qquad
\delta N_b=-\frac{\dot{\rho}_b^2-H^2}{2H^2},
\label{eq:classicallapse}
\end{equation}
where $\dot{\rho}_b^2$ is determined by Eq.~\eqref{eq:rhob}. The parametrization dependence of the background lapse shows explicitly that different values of $b$ correspond to different definitions of time. Similar to the conformal time introduced in the previous sections, the ``cosmological'' time coordinate $t$ therefore implicitly depends on $b$. We continue to leave this dependence implicit to keep the notation compact.

The deviation of the background lapse from unity modifies the tree-level contribution to the two-point function~\cite{Cintia:2026qds}. Including the one-loop infrared corrections, we obtain:
\begin{flalign}
    \langle \psi(x,t)\psi(y,t)\rangle=\int\frac{{\rm d}^3q}{(2\pi)^3} e^{i\vec{q}\cdot(\vec{x}-\vec{y})}\left[\frac{H^2 (1-2\delta {N}_b)+q^2 e^{-2H t}}{2 q^3}\nonumber\right.\\+\left.\frac{ (2-5b)e^{-2 Ht} H^2}{15 \pi ^2 q}(\log ({\Lambda_{\rm UV} L})+Ht)\right]
    \label{eq:classical2}
\end{flalign}
At the order considered, $H^2(1-2\delta N_b)=\dot{\rho}_b^2$, so the coefficient of the $q^{-3}$ term in Eq.~\eqref{eq:b2point} is recovered. By contrast, the tree-level $q^{-1}$ term is unchanged by the lapse correction and retains its classical time dependence. It therefore cannot compensate the $b$-dependence of the one-loop infrared logarithm. The infrared-logarithmic part of the correlator consequently remains $b$-dependent, and the cancellation of the previous section does not apply.

As anticipated, this remaining dependence reflects the different background slicings associated with different values of $b$. Following Ref.~\cite{Cintia:2026qds}, we restore cosmological-time slicing through the transformation
\begin{equation}
\tilde t=t+\xi_b^0(t),
\qquad
\xi_b^0(t)=\delta N_bt+c_b~,
\label{xi}
\end{equation}
which gives $\langle\tilde N\rangle=1$ at one loop. The constant $c_b$ is fixed to reproduce the correct normalization of the scale factor at the initial time. With this choice, all classical scale factors $e^{-2Ht}$ entering the correlator $\eqref{eq:classical2}$ are mapped into their one-loop version $e^{-2\rho_b(\tilde t)}$. Hence, we have
\begin{equation}
    \frac{1}{2 q^3}\left({H^2 (1-2\delta {N}_b)+q^2 e^{-2H t}}\right)\quad \to\quad  \frac{1}{2 q^3}\left({\dot{\rho}_b^2+q^2 e^{-2\rho_b(\tilde{t})}}\right)~.
\end{equation}

The correlator~\eqref{eq:classical2} is matched to Eq.~\eqref{eq:b2point}. This confirms that, when the expansion is organized around the classical scale factor, the scalar two-point functions computed for different values of $b$ agree at the order considered once the background times are matched. Beyond one loop, comparing the scalar two-point function across parametrizations may also require matching the gauge conditions on the fluctuations, as discussed at the beginning of Section~\ref{sect:3}.

\section{Conclusions and Outlook}

In this paper, we have shown that gravitational backreaction must be
consistently included when computing inflationary correlation functions to make manifest
their independence of the way metric fluctuations are parametrized.

As a first check of our expansion scheme, we showed that the metric
one-point function gives the same quantum-corrected scale factor for
every value of $b$ at one loop.

For the scalar two-point function, we established parametrization
independence of its infrared-logarithmic contributions in momentum space. This result is obtained both by expanding around the
quantum-corrected background in cosmological-time FLRW slicing and
by expanding around the classical scale factor and matching the
corresponding time coordinates. The cancellation of the
$q^{-3}\log(a\Lambda_{\rm UV}L)$ contribution, and the corresponding cancellation of the $\log^2$ term in the
position-space two-point function, occurs even without
including gravitational backreaction and holds for arbitrary $b$.
In contrast, the subleading $q^{-1}\log(a \Lambda_{\rm UV}L)$ contributions are parametrization independent only when the backreaction is consistently included. 

Concerning gravitons, we have shown that their quadratic correlators
are $b$-independent at one loop, when restricted to scalar loops,
provided the quantum-corrected Friedmann equations are imposed. 

These results are relevant to the broader question of the quantum
stability of de Sitter spacetime. Infrared divergences have been argued
to generate secular backreaction at two loops~\cite{Tsamis:1996qm} and induce a secular screening of the cosmological constant.
The physical interpretation of this effect remains debated~\cite{Garriga:2007zk}. Related arguments for a possible breakdown of the semiclassical de Sitter description arise
from the corpuscular description\footnote{In the corpuscular approach, classical gravitational backgrounds are
described as many-body quantum states with coherent features, such as coherent states,  built on top of the Minkowski vacuum.
In fact, promoting these configurations to stable vacua is not always reliable, as interactions among their constituents can alter their evolution and
coherence, leading to a departure from the classical description
after a characteristic \emph{quantum break-time}~\cite{Dvali:2013vxa}.
This mechanism has been explored for black
holes~\cite{Dvali:2012en,Dvali:2013eja},
inflationary backgrounds~\cite{Dvali:2013eja,Berezhiani:2016grw,
Berezhiani:2015ola,Berezhiani:2022gnv}, and de Sitter
spacetime~\cite{Dvali:2017eba,Dvali:2024dzf}.
Related effects in nongravitational theories have been studied in~\cite{Dvali:2017ruz,Dvali:2022vzz}.
For foundational work on coherent states, see
Refs.~\cite{Glauber:1963tx,Kibble:1965zza,Zhang:1990fy,Zhang:1999is};
for applications to scalar background dynamics, see
Refs.~\cite{Berezhiani:2020pbv,Berezhiani:2021gph,Berezhiani:2025tkp};
and for gravitational constructions within canonical BRST
quantization, see
Refs.~\cite{Berezhiani:2021zst,Berezhiani:2024boz,Berezhiani:2025roh};
see also Ref.~\cite{Berezhiani:2024pub}.} of gravitational
backgrounds~\cite{Dvali:2013eja,Dvali:2017eba} 
 and from particle production in interacting theories on de Sitter
spacetime~\cite{Polyakov:2007mm,Polyakov:2009nq,Polyakov:2012uc}.
All of this suggests that cumulative quantum effects may invalidate the
semiclassical description, motivating a direct calculation
of backreaction that carefully separates genuine evolution from
gauge and parametrization effects.
In Ref.~\cite{Cintia:2026qds}, we developed an ADM framework --- the same adopted
in this work --- to address this question. We carried out the analysis for $b=0$ and showed that the expansion rate defined in this way remains constant at one loop.

At two loops, the Hamiltonian constraint receives contributions both
from one-loop corrections to the quadratic correlators and from cubic
and quartic correlators entering at this order. A useful simplification
is to restrict the calculation to the mixed scalar--graviton sector,
for which these contributions take the schematic form~\cite{Cintia:2026qds}
\begin{flalign}
\dot{\rho}_\text{2-loop, b=0}^2=H^2+&\frac{1}{6}\langle \dot{\psi}^2+e^{-2\rho}\partial_k\psi\partial^k \psi\rangle_{\text{1-loop}}+\frac{1}{6}e^{-2\rho} \langle\gamma^{im}\gamma^{m j}\partial_i\psi\partial_j\psi- \gamma^{ij}\partial_i\psi\partial_j\psi\rangle_\text{tree-level}\nonumber\\&+\frac{1}{24}\langle \dot{\gamma}_{ij}\dot{\gamma}^{ij}+e^{-2\rho}\partial_k\gamma_{ij}\partial^k{\gamma^{ij}}+4 \dot{\rho}\partial_t\left(\gamma_{ij}\gamma^{ij}\right)\rangle_{\text{1-loop, scalar}}+...\qquad~.
\label{eq:2loopbckg}
\end{flalign}
These correlators may individually exhibit secular growth, as can be seen from the quartic term in the first line. In this case, the growth arises from contracting the graviton insertions with one another and is therefore of purely gravitational origin. The question is whether these secular behaviors cancel when all the correlators are combined in the above expression.
The above formula is derived for $b=0$. Thus, formally the correlators on the right-hand side must likewise be evaluated in the same parametrization. However, these correlators are simpler to compute for $b=1/2$, where
fewer interaction vertices contribute and existing results mostly
derived in this parametrization can be used. 

This paper clarifies to what extent results obtained in one
parametrization can be used in another.
For example, the tensor power spectrum computed for $b=1/2$ in
Ref.~\cite{Ballesteros:2024cef} implies that the scalar-loop correction
to the coincident graviton two-point function contains at most one
infrared logarithm\footnote{Ref.~\cite{Ballesteros:2024cef} shows that, in de Sitter space, the scalar-loop correction to the renormalized dimensionless tensor power spectrum is scale invariant at late times and contains no secular logarithm. The infrared contribution to the coincident correlator $\langle\gamma_{ij}\gamma^{ij}\rangle_{\text{1-loop, scalar}}$ is therefore proportional to $\int_{L^{-1}}^{aH}dq/q$ and can grow at most as $\log(aHL)$.}. Our result extends this conclusion to arbitrary $b$. This implies that the infrared part of the coincident correlator
$\langle\gamma_{ij}\gamma^{ij}\rangle_{\text{1-loop, scalar}}$
grows at most linearly with $Ht$, and its time derivative
contributes only a constant to the two-loop background equation.
The gradient correlator $e^{-2\rho}\langle\partial_k\gamma_{ij}\partial^k\gamma^{ij}\rangle_{\text{1-loop, scalar}}$ likewise gives no secular contribution. In this case, the two spatial derivatives supply a factor of $q^2$ in the external momentum integral, removing its logarithmic infrared divergence. The prefactor $e^{-2\rho}$ compensates the scale-factor dependence of the spatial gradients.

Our results therefore leave two possible sources of secular growth in the mixed scalar--graviton contribution to the background at two loops, namely correlators involving the scalar field and the scalar-loop correction to $\langle\dot{\gamma}_{ij}\dot{\gamma}^{ij}\rangle$.
Establishing whether the remaining contributions cancel requires
a complete calculation, which we leave to future work.

\subsection*{Acknowledgments}
This work received support from the French government under the France 2030 investment plan, as part of the Initiative d'Excellence d'Aix-Marseille Universit\'e - A*MIDEX (AMX-19-IET-012). It was also supported by the ``action th\'ematique" Cosmology-Galaxies (ATCG) of the CNRS/INSU PN Astro and by the {\it Agence Nationale de la Recherche} under the grant ANR-24-CE31-6963-01.

\appendix
\section{Constraint equations and induced quartic interactions}
\label{AppA}
In this Appendix, we solve the Hamiltonian and momentum constraints to quadratic order in the dynamical fluctuations, using the parametrization~\eqref{eq:parametrizatinb}. We then identify the induced quartic interactions and show that they generate no infrared-divergent correction to the scalar power spectrum at one loop, for any value of $b$.

Varying the ADM action with respect to the lapse and shift gives the Hamiltonian and momentum constraints:\begin{flalign}
&{R}^{(3)}-N^{-2}\left(E_{ij}E^{ij}-E^2\right)-N^{-2}\left(\dot{\psi}-N^i\partial_i\psi\right)^2-h^{ij}\partial_i\psi\partial_j\psi-2{\Lambda_\text{cc}}=0~,\label{eq:lapseEq} \\
&\nabla_i\left[N^{-1}\left(E_j^i-\delta_j^i E\right)\right]-N^{-1}\left(\dot{\psi}-N^i\partial_i\psi\right)\partial_j\psi =0\label{eq:shiftEq}.
\end{flalign}
We define the following decomposition for the constrained variables
\begin{equation}
    N=1+n,\quad N^i=\partial^i\chi+v^i,\quad \partial_iv^i=0,\quad v_i=e^{2\rho_b}\delta_{ij} v^j~,
    \label{eq:decnond}
\end{equation}
which is compatible with the gauge-fixing~\eqref{eq:GF} if the new fields $n$, $\chi$ and $v^i$ have vanishing expectation values.
Expanding Eqs.~\eqref{eq:lapseEq} and~\eqref{eq:shiftEq} to second order in the dynamical variables and to first order in the constrained ones, we obtain the following perturbed Hamiltonian constraint equation 
\begin{flalign}
12n\dot{\rho}^{\,2}
+4\dot{\rho}\,\partial^2\chi &
\, =
-\biggr\{2\Lambda_{\mathrm{cc}}-6\dot{\rho}^{\,2}+\dot{\psi}^{\,2}
+e^{-2\rho}\partial_i\psi\,\partial^i\psi
\nonumber+\frac{1}{4}\dot{\gamma}_{ij}\dot{\gamma}^{ij}
+\frac{1}{4}e^{-2\rho}
  \partial_k\gamma_{ij}\,\partial^k\gamma^{ij}
\nonumber\\
&+\frac{1-2b}{2}e^{-2\rho}
\left[
  \partial_i\partial_j\!\left(\gamma_{im}\gamma_{mj}\right)
  -\partial^2\!\left(\gamma_{ij}\gamma^{ij}\right)
\right]
+(1-2b)\dot{\rho}
\left(
  \gamma_{ij}\dot{\gamma}^{ij}
  +\dot{\gamma}_{ij}\gamma^{ij}
\right)\biggr\} ~,
\label{eq:lapse2}
\end{flalign}
and the momentum constraint equation
\begin{flalign}
2\dot{\rho}\,\partial_j n
-\frac{1}{2}e^{-2\rho}\partial^2 v_j
=&
\dot{\psi}\,\partial_j\psi
+\frac{1-b}{2}\,
 \gamma_{mi}\,\partial_i\dot{\gamma}_{mj}
-\frac{b}{2}\,
 \dot{\gamma}_{mi}\,\partial_i\gamma_{mj}
\nonumber\\
&+\frac{1}{4}\,
 \dot{\gamma}_{mi}\,\partial_j\gamma_{mi}
-\frac{1-2b}{2}\,
 \partial_j\!\left(
   \gamma_{mi}\dot{\gamma}_{im}
 \right) \, .
\end{flalign}
Here, composite operators containing time derivatives have to be understood as symmetrized (or Weyl-ordered). This prescription ensures that $\chi$, $n$ and $v_j$ are Hermitian at this order.

These equations can be solved as in Refs.~\cite{Seery:2006vu, Dimastrogiovanni:2008af,Cintia:2026qds}. The quadratic lapse and shift solutions satisfying the background conditions~\eqref{eq:GF} are
\begin{flalign}
n={}&
\frac{\partial^{-2}}{2\dot{\rho}}
\left[
\dot{\psi}\,\partial^2\psi
+\partial^i\dot{\psi}\,\partial_i\psi
+\frac{1-2b}{2}\,
 \partial^j\gamma_{mi}\,\partial_i\dot{\gamma}_{mj}
+\frac{1}{4}\,
 \partial^j\!\left(
   \dot{\gamma}_{mi}\,\partial_j\gamma_{mi}
 \right)
\right]
&&\nonumber\\
&-\frac{1-2b}{4\dot{\rho}}
\left[
\dot{\gamma}_{mi}\gamma_{im}
-\left\langle
  \dot{\gamma}_{mi}\gamma_{im}
 \right\rangle
\right]\,,
&&\label{eq:2n}\\[0.5em]
v_j={}&
2e^{2\rho}\partial^{-4}
\bigg\{
\partial_j\dot{\psi}\,\partial^2\psi
-\partial_l\dot{\psi}\,\partial_j\partial_l\psi
+\partial_j\partial_l\dot{\psi}\,\partial_l\psi
-\partial^2\dot{\psi}\,\partial_j\psi
&&\nonumber\\
&\quad
+\frac{1-2b}{2}\,
 \partial_j\!\left(
   \partial_l\gamma_{mi}\,
   \partial_i\dot{\gamma}_{ml}
 \right)
-\frac{1-b}{2}\,
 \partial^2\!\left(
   \gamma_{mi}\,\partial_i\dot{\gamma}_{mj}
 \right)
+\frac{b}{2}\,
 \partial^2\!\left(
   \dot{\gamma}_{mi}\,\partial_i\gamma_{mj}
 \right)
&&\nonumber\\
&\quad
+\frac{1}{4}\,
 \partial_j\partial_l\!\left(
   \dot{\gamma}_{mi}\,\partial_l\gamma_{mi}
 \right)
-\frac{1}{4}\,
 \partial^2\!\left(
   \dot{\gamma}_{mi}\,\partial_j\gamma_{mi}
 \right)
\bigg\}\,,
&&\label{eq:vector-shift-solution}\\[0.5em]
\chi={}&
-\frac{\partial^{-2}}{4\dot{\rho}}
\bigg\{
\dot{\psi}^{\,2}
+e^{-2\rho}\partial_k\psi\,\partial^k\psi
+\frac{1}{4}\dot{\gamma}_{ij}\dot{\gamma}^{ij}
+\frac{1}{4}e^{-2\rho}
 \partial_k\gamma_{ij}\,\partial^k\gamma^{ij}
&&\nonumber\\
&\quad
+\frac{1-2b}{2}e^{-2\rho}
\left[
  \partial_i\partial_j\!\left(
    \gamma_{im}\gamma_{mj}
  \right)
  -\partial^2\!\left(
    \gamma_{ij}\gamma^{ij}
  \right)
\right]
+(1-2b)\dot{\rho}
\left(
  \gamma_{ij}\dot{\gamma}^{ij}
  +\dot{\gamma}_{ij}\gamma^{ij}
\right)
+12\dot{\rho}^{\,2}n
&&\nonumber\\
&\quad
-\langle
\dot{\psi}^{\,2}
+e^{-2\rho}\partial_k\psi\,\partial^k\psi
+\frac{1}{4}\dot{\gamma}_{ij}\dot{\gamma}^{ij}
+\frac{1}{4}e^{-2\rho}
 \partial_k\gamma_{ij}\,\partial^k\gamma^{ij}
+(1-2b)\dot{\rho}
\left(
  \gamma_{ij}\dot{\gamma}^{ij}
  +\dot{\gamma}_{ij}\gamma^{ij}
\right)
\rangle
\bigg\}\,.
&&\label{eq:2chi}
\end{flalign}
We leave the solution for $n$ implicit in Eq.~\eqref{eq:2chi} to keep the expression compact.
 
In the remainder of this Appendix, we derive the interactions induced by substituting the solutions for the lapse and shift back into the ADM action. We first consider the terms that are independent of the lapse and shift perturbations. Expanding Eq.~\eqref{eq:ADMaction} and retaining the operators relevant to our calculation, we obtain
\begin{flalign}
{S}_\text{dyn}=&
\frac{1}{2}\int d^4x\,e^{3\rho_b}\left\{
\frac{1}{4}\dot{\gamma}_{ij}\dot{\gamma}^{ij}-\frac{1}{4}e^{-2\rho_b}\partial_k \gamma_{ij}\partial^k \gamma^{ij}+\left(1-\frac{1}{4}\gamma_{ij}\gamma^{ij}+\frac{b}{2}\gamma_{ij}\gamma^{ij}\right)\left(\dot{\psi}^2-e^{-2\rho_b}\partial_i\psi\partial^i \psi\right)\right.\nonumber\\&\left.+{e^{-2\rho_b}}\gamma^{ij}\partial_i\psi \partial_j\psi-(1-b)\,{e^{-2\rho_b}}\gamma^{im}\gamma^{mj}\partial_i\psi \partial_j\psi-\frac{1-2b}{2}\left(3\dot{\rho}_b^2+2\ddot{\rho}_b-\Lambda_\text{cc}\right)\gamma_{ij}\gamma^{ij}\right\}~.
\label{eq:actionDyn}
\end{flalign}
To derive the free and interaction Hamiltonians in Eqs.~\eqref{eq:scalar-Hamiltonian}--\eqref{eq:intH4} from the action above, we must account for the fact that interactions modify the relation between $\dot{\psi}$ and its conjugate momentum $\pi_\psi$.  We therefore first derive the full Hamiltonian by eliminating all occurrences of $\dot{\psi}$ in favor of $\pi_\psi$ using the full Lagrangian. Once the Hamiltonian is split into its free and interacting parts, we can use the free relation between $\pi_\psi$ and $\dot{\psi}$ to express the interaction Hamiltonian in terms of interaction-picture fields. See Ref.~\cite{Chen:2017ryl} for more details.

We now turn to the terms involving the lapse and shift perturbations. Since $n$ and $N^i$ start at quadratic order in the dynamical fields, we retain terms up to second order in these variables that contribute through fourth order in $\psi$ and $\gamma_{ij}$. The corresponding part of the action reads
\begin{align}
S=\frac{1}{2}\int &d^4x\,e^{3\rho_b}\bigg\{
n\biggl[6\dot{\rho}_b^{\,2}-2\Lambda_{\mathrm{cc}}
-\frac{1-2b}{2}(3\dot{\rho}_b^{\,2}-\Lambda_{\mathrm{cc}})
 \gamma_{ij}\gamma^{ij}
-\frac{1}{4}\dot{\gamma}_{ij}\dot{\gamma}^{ij}
-(1-2b)\dot{\rho}_b\,\partial_t(\gamma_{ij}\gamma^{ij})
\nonumber\\
 &
 -e^{-2\rho_b}\left(
 \frac{1}{4}\partial_k\gamma_{ij}\partial^k\gamma^{ij}
 +\frac{1-2b}{2}\left[
\partial_i\partial_j(\gamma_{im}\gamma_{mj})
 -\partial^2(\gamma_{ij}\gamma^{ij})\right]\right)-\dot{\psi}^2-e^{-2\rho_b} \partial_k \psi \partial^k \psi\bigg]
 \nonumber\\
 &+\frac{1}{2}\partial_mN^n\partial^m N_n
 -\frac{1}{2}(\partial_kN^k)^2
 +\dot{\gamma}_{mn}\gamma^{jn}\partial_jN^m
 -\frac{1}{2}\dot{\gamma}_{mn}N^k\partial_k\gamma_{mn}
 -(1-2b)\dot{\gamma}_{mn}\gamma^{mn}\partial_kN^k
 \nonumber\\
 &-b
 \partial_t(\gamma_{kl}\gamma_{lj})\partial_jN^k-6\dot{\rho}_b^2 n^2-4\dot{\rho}_bn\partial_k N^k-2\dot{\psi}N^k \partial_k \psi
 \biggr\}.
 \end{align}
By using the definition of $\rho_b$ given by Eq.~\eqref{eq:rhob} and the decomposition~\eqref{eq:decnond}, this action reduces to
\begin{align}
S=\frac{1}{2}\int &d^4x\,a^3
\Bigg\{
-n\Bigg[
E(\psi,\gamma)-\langle E(\psi,\gamma)\rangle
+\frac{1-2b}{2a^2}
\left[
 \partial_i\partial_j(\gamma_{im}\gamma_{mj})
-\partial^2(\gamma_{ij}\gamma^{ij})
\right]
\Bigg]
\nonumber\\
&+\frac{1}{2a^4}\,
 \partial_m v_n\,\partial^m v_n
+\dot{\gamma}_{mn}\gamma^{jn}
 \partial_j(v^m+\partial^m\chi)
-\frac{1}{2}\dot{\gamma}_{mn}
 (v^k+\partial^k\chi)\,\partial_k\gamma_{mn}
-2\dot{\psi}\,
 (v^k+\partial^k\chi)\,\partial_k\psi
\nonumber\\
&-(1-2b)\dot{\gamma}_{mn}\gamma^{mn}\partial^2\chi
-b\,\partial_t(\gamma_{k\ell}\gamma_{\ell j})
 \partial_j(v^k+\partial^k\chi)
-6H^2n^2
-4Hn\,\partial^2\chi
\Bigg\},
\label{eq:constraintvert}
\end{align}
where we defined
\begin{equation}
E(\psi,\gamma)
=
\dot{\psi}^{\,2}
+\frac{1}{a^2}\partial_k\psi\,\partial^k\psi
+\frac{1}{4}\dot{\gamma}_{ij}\dot{\gamma}^{ij}
+\frac{1}{4a^2}\partial_k\gamma_{ij}\,\partial^k\gamma^{ij}
+(1-2b)H\,\partial_t(\gamma_{ij}\gamma^{ij})\,.
\end{equation}
The quadratic sources coupled to $n$ and $N^j$ have vanishing expectation values. They therefore generate no tadpoles for the lapse and shift fluctuations, consistent with the background gauge conditions $\langle n\rangle=\langle N^j\rangle=0$.

We can now ask whether the interactions induced by the constraints contribute to the infrared-divergent part of the scalar power spectrum. After substituting the solutions for $n$ and $N^j$ into Eq.~\eqref{eq:constraintvert}, the quartic operators relevant to the scalar two-point function are of the form $\psi^2\gamma^2$ and $\psi^4$.

Let us first consider the mixed operators. Writing $n=n_\psi+n_\gamma$ and $N^j=N_\psi^j+N_\gamma^j$, their contribution takes the schematic form
\begin{equation}
S_{\gamma^2\psi^2}\sim\int {\rm d}^4xa^3
\left[
n_\psi\mathcal{O}_1(\gamma^2)
+N_\psi^j\mathcal{O}_2^{j}(\gamma^2)
+n_\gamma\mathcal{O}_3(\psi^2)
+N_\gamma^j\mathcal{O}_4^{j}(\psi^2)
\right],
\end{equation}
where the operators $\mathcal O$ have vanishing expectation value. In the one-loop scalar two-point function, both external insertions are scalars. The two gravitons at the vertex must therefore contract with one another, giving the expectation value of either a tensor source or a tensor contribution to the lapse or shift. Each of these expectation values vanishes, so the mixed operators give no one-loop correction to the scalar power spectrum.

For the operators quartic in $\psi$, we have schematically
\begin{equation}
S_{\psi^4}\sim\int {\rm d}^4x\,a^3
\left[n_\psi\mathcal{O}_5(\psi^2)
+N_\psi^j\mathcal{O}_{5}^j(\psi^2)\right].
\end{equation}
Contractions within a single bilinear vanish for the same reason as above. In this case, however, the internal scalar propagator can also connect one field from each bilinear. These cross contractions can give a nonzero correction, and we must check their behavior as the loop momentum becomes soft.

To see this, let $\vec{k}$ be the momentum of the internal scalar and $\vec{q}$ the external momentum.  The inverse Laplacians in $n_\psi$ and $N_\psi^j$ act on the bilinear as a whole and therefore carry momentum $\vec{k}+\vec{q}$, with this choice of momentum routing. For fixed $\vec{q}\neq0$, the kernels $|\vec{k}+\vec{q}|^{-2}$ and $|\vec{k}+\vec{q}|^{-4}$ approach $\vec{q}^{-2}$ and $\vec{q}^{-4}$ as $k\to0$. Moreover, at least one derivative acts on the internal scalar propagator, suppressing its soft-momentum singularity. The integral over the soft scalar momentum is therefore infrared finite. Thus, the quartic interactions induced by the constraints generate no additional logarithm from this sector.

\section{Evaluating the scalar two-point function}
\label{AppB}

In this Appendix, we compute the infrared-logarithmic contribution
to the scalar two-point function generated by a single insertion of the
quartic Hamiltonian. Using the Dyson series~\eqref{eq:Dyson2h}, this contribution reads
\begin{align}
\langle\psi(\vec{x},\tau)\psi(\vec{y},\tau)\rangle_{H_4}
={}&-2\,\operatorname{Im}
\int_{-\infty_+}^{\tau}\!{\rm d}\tau_1
\int{\rm d}^3z\,
\bigl\langle
\mathcal{H}_4(\vec z,\tau_1)
\psi(\vec x,\tau)\psi(\vec y,\tau)
\bigr\rangle
\nonumber\\
={}&-4\,\operatorname{Im}
\int_{-\infty_+}^{\tau}\!{\rm d}\tau_1\,a^2(\tau_1)
\int^{\Lambda_c(\tau_1)}
\frac{{\rm d}^3q\,{\rm d}^3k}{(2\pi)^6}\,
e^{{\rm i}\vec q\cdot(\vec x-\vec y)}
|\gamma_k(\tau_1)|^2\,\bigl[\psi_q^*(\tau)\bigr]^2
\nonumber\\
&\times\left[
(1-2b)\left(
[\psi'_q(\tau_1)]^2-q^2\psi_q^2(\tau_1)
\right)
+2(1-b)q^2\psi_q^2(\tau_1)\sin^2\theta_{qk}
\right].
\end{align}
Here, $\mathcal{H}_4$ is the Hamiltonian density associated with the interaction Hamiltonian~\eqref{eq:intH4}. The angle $\theta_{qk}$ between $\vec{q}$
and $\vec{k}$ enters through the contraction of the graviton
polarization tensors with the external momentum
\begin{equation}
    \sum_s \epsilon_s^{im}(\vec{k})
    \bigl[\epsilon_s^{mj}(\vec{k})\bigr]^* q_i q_j
    = 2q^2\sin^2\theta_{qk}\,.
\end{equation}

To evaluate this expression, it is convenient to perform the time integral first. However, here we regulate the momentum integrals using a time-dependent comoving cutoff
$\Lambda_c(\tau_1)=\Lambda_{\rm UV}a(\tau_1)$. Exchanging the order of integration therefore requires adjusting the integration limits accordingly. Notice that the unregulated integrals are divergent, so their order cannot be exchanged without first specifying the regularization prescription.
For this contour, exchanging the order of integration gives
\begin{equation}
\int_{-\infty_+}^{\tau}\!{\rm d}\tau_1
\int^{\Lambda_c(\tau_1)}\!\!{\rm d}q
\int^{\Lambda_c(\tau_1)}\!\!{\rm d}k
=
\int_0^{\Lambda_c(\tau)_+}\!\!{\rm d}q\left(
\int_0^q\!{\rm d}k
\int_{-(\frac{\Lambda_{\rm UV}}{Hq})_+}^{\tau}\!\!{\rm d}\tau_1
+
\int_q^{\Lambda_c(\tau)_+}\!{\rm d}k
\int_{-(\frac{\Lambda_{\rm UV}}{Hk})_+}^{\tau}\!\!{\rm d}\tau_1\right)~.
\label{eq:contourD11}
\end{equation}

The prescriptions on the momentum integrals are chosen to damp the oscillatory terms in the limit $\Lambda\to\infty$. 
One subtlety with a time-dependent cutoff on momentum is that, once $\tau_1$ is continued
to the complex time contour, the bound $\Lambda_{\rm UV}a(\tau_1)$
can acquire an imaginary part and change the damping of the
oscillatory terms in the time integral. We therefore use
$\Lambda_{\rm UV}|a(\tau_1)|$ to keep the momentum bound real
along the contour. This makes the exchange of the integration order less straightforward. After reshuffling the limits, we therefore introduce prescriptions on the momentum integrals chosen to reproduce the damping associated with the original contour.
One way to fix these prescriptions is to consider a position space correlation
function that can be evaluated in both orders of integration, such as $\langle\partial_i\psi(x,t)\partial^i\psi(x,t)\rangle$. We can then determine the prescription that reproduces the correct damping and apply it to correlation functions for which this procedure is not directly available, such as the two-point function considered above.

At fixed, nonzero external momentum $q$, we extract the
infrared-divergent terms by retaining only the contribution from the upper endpoint $\tau_1=\tau$. Focusing on these terms, Eq.~\eqref{eq:H4res} follows. In contrast, with the prescription described above, the lower-endpoint contributions are either exponentially suppressed as $\Lambda_{\rm UV}\to\infty$ or scale as powers of this cutoff. These terms must nevertheless be kept when checking the freezing of the power spectrum on superhorizon scales~\cite{Senatore:2009cf}. The lower-endpoint terms must also be kept when transforming back to position space. In this case, the Fourier integral samples momenta $q$ close to $\Lambda_c(\tau)$, where the lower endpoint approaches $\tau$. The fixed-$q$ estimate therefore need not hold uniformly over the Fourier integration range. 

\bibliographystyle{JHEP}
 \bibliography{bibl.bib}

@article{Boyanovsky:2005sh,
    author = "Boyanovsky, D. and de Vega, Hector J. and Sanchez, Norma G.",
    title = "{Quantum corrections to slow roll inflation and new scaling of superhorizon fluctuations}",
    eprint = "astro-ph/0503669",
    archivePrefix = "arXiv",
    doi = "10.1016/j.nuclphysb.2006.04.010",
    journal = "Nucl. Phys. B",
    volume = "747",
    pages = "25--54",
    year = "2006"
}

@article{Boyanovsky:2004ph,
    author = "Boyanovsky, D. and de Vega, Hector J. and Sanchez, Norma G.",
    title = "{Particle decay during inflation: Self-decay of inflaton quantum fluctuations during slow roll}",
    eprint = "astro-ph/0409406",
    archivePrefix = "arXiv",
    doi = "10.1103/PhysRevD.71.023509",
    journal = "Phys. Rev. D",
    volume = "71",
    pages = "023509",
    year = "2005"
}

@article{Miao:2017vly,
    author = "Miao, S. P. and Tsamis, N. C. and Woodard, R. P.",
    title = "{Invariant measure of the one-loop quantum gravitational backreaction on inflation}",
    eprint = "1702.05694",
    archivePrefix = "arXiv",
    primaryClass = "gr-qc",
    reportNumber = "UFIFT-QG-17-01, CCTP-2017-1",
    doi = "10.1103/PhysRevD.95.125008",
    journal = "Phys. Rev. D",
    volume = "95",
    number = "12",
    pages = "125008",
    year = "2017"
}

@article{Braglia:2025qrb,
    author = "Braglia, Matteo and Pinol, Lucas",
    title = "{Freezing of the renormalized one-loop primordial scalar power spectrum}",
    eprint = "2504.13136",
    archivePrefix = "arXiv",
    primaryClass = "astro-ph.CO",
    doi = "10.1103/5jkv-mj3w",
    journal = "Phys. Rev. D",
    volume = "113",
    number = "6",
    pages = "L061302",
    year = "2026"
}

@article{Allen:1985ux,
    author = "Allen, Bruce",
    title = "{Vacuum States in de Sitter Space}",
    reportNumber = "UCSB-TH-3-1985",
    doi = "10.1103/PhysRevD.32.3136",
    journal = "Phys. Rev. D",
    volume = "32",
    pages = "3136",
    year = "1985"
}

@article{Polyakov:2007mm,
    author = "Polyakov, A. M.",
    title = "{De Sitter space and eternity}",
    eprint = "0709.2899",
    archivePrefix = "arXiv",
    primaryClass = "hep-th",
    reportNumber = "PUPT-2244",
    doi = "10.1016/j.nuclphysb.2008.01.002",
    journal = "Nucl. Phys. B",
    volume = "797",
    pages = "199--217",
    year = "2008"
}

@article{Polyakov:2009nq,
    author = "Polyakov, A. M.",
    title = "{Decay of Vacuum Energy}",
    eprint = "0912.5503",
    archivePrefix = "arXiv",
    primaryClass = "hep-th",
    reportNumber = "PUPT-2320",
    doi = "10.1016/j.nuclphysb.2010.03.021",
    journal = "Nucl. Phys. B",
    volume = "834",
    pages = "316--329",
    year = "2010"
}

@article{Polyakov:2012uc,
    author = "Polyakov, A. M.",
    title = "{Infrared instability of the de Sitter space}",
    eprint = "1209.4135",
    archivePrefix = "arXiv",
    primaryClass = "hep-th",
    month = "9",
    year = "2012"
}

@article{Dvali:2017eba,
    author = "Dvali, Gia and Gomez, Cesar and Zell, Sebastian",
    title = "{Quantum Break-Time of de Sitter}",
    eprint = "1701.08776",
    archivePrefix = "arXiv",
    primaryClass = "hep-th",
    reportNumber = "LMU-ASC-08-17, MPP-2017-10, LMU-ASC 08/17, MPP-2017-10",
    doi = "10.1088/1475-7516/2017/06/028",
    journal = "JCAP",
    volume = "06",
    pages = "028",
    year = "2017"
}

@article{Berezhiani:2016grw,
    author = "Berezhiani, Lasha",
    title = "{On Corpuscular Theory of Inflation}",
    eprint = "1610.08433",
    archivePrefix = "arXiv",
    primaryClass = "hep-th",
    doi = "10.1140/epjc/s10052-017-4672-5",
    journal = "Eur. Phys. J. C",
    volume = "77",
    number = "2",
    pages = "106",
    year = "2017"
}

@article{Giddings:2010nc,
    author = "Giddings, Steven B. and Sloth, Martin S.",
    title = "{Semiclassical relations and IR effects in de Sitter and slow-roll space-times}",
    eprint = "1005.1056",
    archivePrefix = "arXiv",
    primaryClass = "hep-th",
    reportNumber = "CERN-PH-TH-2010-095",
    doi = "10.1088/1475-7516/2011/01/023",
    journal = "JCAP",
    volume = "01",
    pages = "023",
    year = "2011"
}

@article{Senatore:2009cf,
    author = "Senatore, Leonardo and Zaldarriaga, Matias",
    title = "{On Loops in Inflation}",
    eprint = "0912.2734",
    archivePrefix = "arXiv",
    primaryClass = "hep-th",
    doi = "10.1007/JHEP12(2010)008",
    journal = "JHEP",
    volume = "12",
    pages = "008",
    year = "2010"
}

@article{Garriga:2007zk,
    author = "Garriga, Jaume and Tanaka, Takahiro",
    title = "{Can infrared gravitons screen Lambda?}",
    eprint = "0706.0295",
    archivePrefix = "arXiv",
    primaryClass = "hep-th",
    reportNumber = "KUNS-2076",
    doi = "10.1103/PhysRevD.77.024021",
    journal = "Phys. Rev. D",
    volume = "77",
    pages = "024021",
    year = "2008"
}

@article{Tsamis:1996qm,
    author = "Tsamis, N. C. and Woodard, R. P.",
    title = "{The Quantum gravitational back reaction on inflation}",
    eprint = "hep-ph/9602316",
    archivePrefix = "arXiv",
    reportNumber = "CPTH-S422-1295, CRETE-96-13, UFIFT-HEP-96-5",
    doi = "10.1006/aphy.1997.5613",
    journal = "Annals Phys.",
    volume = "253",
    pages = "1--54",
    year = "1997"
}

@article{Starobinsky:1994bd,
    author = "Starobinsky, Alexei A. and Yokoyama, Junichi",
    title = "{Equilibrium state of a selfinteracting scalar field in the De Sitter background}",
    eprint = "astro-ph/9407016",
    archivePrefix = "arXiv",
    reportNumber = "YITP-U-94-12",
    doi = "10.1103/PhysRevD.50.6357",
    journal = "Phys. Rev. D",
    volume = "50",
    pages = "6357--6368",
    year = "1994"
}

@article{Starobinsky:1986fx,
    author = "Starobinsky, Alexei A.",
    title = "{STOCHASTIC DE SITTER (INFLATIONARY) STAGE IN THE EARLY UNIVERSE}",
    doi = "10.1007/3-540-16452-9_6",
    journal = "Lect. Notes Phys.",
    volume = "246",
    pages = "107--126",
    year = "1986"
}

@article{Gorbenko:2019rza,
    author = "Gorbenko, Victor and Senatore, Leonardo",
    title = "{$\lambda \phi^4$ in dS}",
    eprint = "1911.00022",
    archivePrefix = "arXiv",
    primaryClass = "hep-th",
    month = "10",
    year = "2019"
}

@article{Baumgart:2019clc,
    author = "Baumgart, Matthew and Sundrum, Raman",
    title = "{De Sitter Diagrammar and the Resummation of Time}",
    eprint = "1912.09502",
    archivePrefix = "arXiv",
    primaryClass = "hep-th",
    doi = "10.1007/JHEP07(2020)119",
    journal = "JHEP",
    volume = "07",
    pages = "119",
    year = "2020"
}

@article{Berezhiani:2024boz,
    author = "Berezhiani, Lasha and Dvali, Gia and Sakhelashvili, Otari",
    title = "{Consistent canonical quantization of gravity: Recovery of classical GR from BRST-invariant coherent states}",
    eprint = "2409.18777",
    archivePrefix = "arXiv",
    primaryClass = "hep-th",
    doi = "10.1103/652w-ym62",
    journal = "Phys. Rev. D",
    volume = "113",
    number = "12",
    pages = "125032",
    year = "2026"
}

@article{Berezhiani:2021gph,
    author = "Berezhiani, Lasha and Cintia, Giordano and Zantedeschi, Michael",
    title = "{Background-field method and initial-time singularity for coherent states}",
    eprint = "2108.13235",
    archivePrefix = "arXiv",
    primaryClass = "hep-th",
    doi = "10.1103/PhysRevD.105.045003",
    journal = "Phys. Rev. D",
    volume = "105",
    number = "4",
    pages = "045003",
    year = "2022"
}

@article{Dvali:2013vxa,
    author = "Dvali, Gia and Flassig, Daniel and Gomez, Cesar and Pritzel, Alexander and Wintergerst, Nico",
    title = "{Scrambling in the Black Hole Portrait}",
    eprint = "1307.3458",
    archivePrefix = "arXiv",
    primaryClass = "hep-th",
    reportNumber = "LMU-ASC-50-13, LMU-ASC 50/13",
    doi = "10.1103/PhysRevD.88.124041",
    journal = "Phys. Rev. D",
    volume = "88",
    number = "12",
    pages = "124041",
    year = "2013"
}

@article{Dvali:2012en,
    author = "Dvali, Gia and Gomez, Cesar",
    title = "{Black Holes as Critical Point of Quantum Phase Transition}",
    eprint = "1207.4059",
    archivePrefix = "arXiv",
    primaryClass = "hep-th",
    doi = "10.1140/epjc/s10052-014-2752-3",
    journal = "Eur. Phys. J. C",
    volume = "74",
    pages = "2752",
    year = "2014"
}

@article{Dvali:2013eja,
    author = "Dvali, Gia and Gomez, Cesar",
    title = "{Quantum Compositeness of Gravity: Black Holes, AdS and Inflation}",
    eprint = "1312.4795",
    archivePrefix = "arXiv",
    primaryClass = "hep-th",
    doi = "10.1088/1475-7516/2014/01/023",
    journal = "JCAP",
    volume = "01",
    pages = "023",
    year = "2014"
}

@article{Berezhiani:2021zst,
    author = "Berezhiani, Lasha and Dvali, Gia and Sakhelashvili, Otari",
    title = "{de Sitter space as a BRST invariant coherent state of gravitons}",
    eprint = "2111.12022",
    archivePrefix = "arXiv",
    primaryClass = "hep-th",
    doi = "10.1103/PhysRevD.105.025022",
    journal = "Phys. Rev. D",
    volume = "105",
    number = "2",
    pages = "025022",
    year = "2022"
}

@article{Berezhiani:2024pub,
    author = "Berezhiani, Lasha and Dvali, Gia and Sakhelashvili, Otari",
    title = "{Coherent states in gauge theories: Topological defects and other classical configurations}",
    eprint = "2411.11657",
    archivePrefix = "arXiv",
    primaryClass = "hep-th",
    doi = "10.1103/PhysRevD.111.065018",
    journal = "Phys. Rev. D",
    volume = "111",
    number = "6",
    pages = "065018",
    year = "2025"
}

@article{Dvali:2017ruz,
    author = "Dvali, Gia and Zell, Sebastian",
    title = "{Classicality and Quantum Break-Time for Cosmic Axions}",
    eprint = "1710.00835",
    archivePrefix = "arXiv",
    primaryClass = "hep-ph",
    reportNumber = "LMU-ASC-59-17, LMU-ASC 59/17",
    doi = "10.1088/1475-7516/2018/07/064",
    journal = "JCAP",
    volume = "07",
    pages = "064",
    year = "2018"
}

@article{Dvali:2022vzz,
    author = "Dvali, Gia and Eisemann, Lukas",
    title = "{Perturbative understanding of nonperturbative processes and quantumization versus classicalization}",
    eprint = "2211.02618",
    archivePrefix = "arXiv",
    primaryClass = "hep-th",
    doi = "10.1103/PhysRevD.106.125019",
    journal = "Phys. Rev. D",
    volume = "106",
    number = "12",
    pages = "125019",
    year = "2022"
}

@article{Berezhiani:2022gnv,
    author = "Berezhiani, Lasha and Trodden, Mark",
    title = "{A relativistic gas of inflatons as an initial state for inflation}",
    eprint = "2211.06222",
    archivePrefix = "arXiv",
    primaryClass = "hep-th",
    doi = "10.1016/j.physletb.2023.137852",
    journal = "Phys. Lett. B",
    volume = "840",
    pages = "137852",
    year = "2023"
}

@article{Berezhiani:2015ola,
    author = "Berezhiani, Lasha and Trodden, Mark",
    title = "{How Likely are Constituent Quanta to Initiate Inflation?}",
    eprint = "1504.01730",
    archivePrefix = "arXiv",
    primaryClass = "hep-th",
    doi = "10.1016/j.physletb.2015.08.007",
    journal = "Phys. Lett. B",
    volume = "749",
    pages = "425--430",
    year = "2015"
}

@article{Berezhiani:2020pbv,
    author = "Berezhiani, Lasha and Zantedeschi, Michael",
    title = "{Evolution of coherent states as quantum counterpart of classical dynamics}",
    eprint = "2011.11229",
    archivePrefix = "arXiv",
    primaryClass = "hep-th",
    doi = "10.1103/PhysRevD.104.085007",
    journal = "Phys. Rev. D",
    volume = "104",
    number = "8",
    pages = "085007",
    year = "2021"
}

@article{Franciolini:2023agm,
   author = "Franciolini, Gabriele and Iovino, Antonio Junior and Taoso, Marco and Urbano, Alfredo",
    title = "{Perturbativity in the presence of ultraslow-roll dynamics}",
    eprint = "2305.03491",
    archivePrefix = "arXiv",
    primaryClass = "astro-ph.CO",
    doi = "10.1103/PhysRevD.109.123550",
    journal = "Phys. Rev. D",
    volume = "109",
    number = "12",
    pages = "123550",
    year = "2024"
}

@article{Kristiano:2022maq,
    author = "Kristiano, Jason and Yokoyama, Jun'ichi",
    title = "{Constraining Primordial Black Hole Formation from Single-Field Inflation}",
    eprint = "2211.03395",
    archivePrefix = "arXiv",
    primaryClass = "hep-th",
    reportNumber = "RESCEU-20/22",
    doi = "10.1103/PhysRevLett.132.221003",
    journal = "Phys. Rev. Lett.",
    volume = "132",
    number = "22",
    pages = "221003",
    year = "2024"
}

@article{Inomata:2025bqw,
    author = "Inomata, Keisuke",
    title = "{Conservation of superhorizon curvature perturbations at one loop: Backreaction in the in-in formalism and renormalization}",
    eprint = "2502.08707",
    archivePrefix = "arXiv",
    primaryClass = "astro-ph.CO",
    doi = "10.1103/PhysRevD.111.103504",
    journal = "Phys. Rev. D",
    volume = "111",
    number = "10",
    pages = "103504",
    year = "2025"
}

@article{Boyanovsky:2005px,
    author = "Boyanovsky, D. and de Vega, Hector J. and Sanchez, Norma G.",
    title = "{Quantum corrections to the inflaton potential and the power spectra from superhorizon modes and trace anomalies}",
    eprint = "astro-ph/0507596",
    archivePrefix = "arXiv",
    doi = "10.1103/PhysRevD.72.103006",
    journal = "Phys. Rev. D",
    volume = "72",
    pages = "103006",
    year = "2005"
}

@article{Berezhiani:2025roh,
    author = "Berezhiani, Lasha and Dvali, Gia and Sakhelashvili, Otari",
    title = "{On time-evolution in quantum gravity}",
    eprint = "2510.16543",
    archivePrefix = "arXiv",
    primaryClass = "hep-th",
    doi = "10.1016/j.physletb.2026.140768",
    journal = "Phys. Lett. B",
    volume = "880",
    pages = "140768",
    year = "2026"
}

@article{Berezhiani:2025tkp,
    author = "Berezhiani, Lasha and Cintia, Giordano and Contri, Giacomo",
    title = "{Coherence and quantum stability of relativistic superfluid states}",
    eprint = "2509.21667",
    archivePrefix = "arXiv",
    primaryClass = "hep-th",
    doi = "10.1007/JHEP07(2026)077",
    journal = "JHEP",
    volume = "07",
    pages = "077",
    year = "2026"
}

@article{Seery:2006vu,
    author = "Seery, David and Lidsey, James E. and Sloth, Martin S.",
    title = "{The inflationary trispectrum}",
    eprint = "astro-ph/0610210",
    archivePrefix = "arXiv",
    doi = "10.1088/1475-7516/2007/01/027",
    journal = "JCAP",
    volume = "01",
    pages = "027",
    year = "2007"
}

@article{Dimastrogiovanni:2008af,
    author = "Dimastrogiovanni, Emanuela and Bartolo, Nicola",
    title = "{One-loop graviton corrections to the curvature perturbation from inflation}",
    eprint = "0807.2790",
    archivePrefix = "arXiv",
    primaryClass = "astro-ph",
    doi = "10.1088/1475-7516/2008/11/016",
    journal = "JCAP",
    volume = "11",
    pages = "016",
    year = "2008"
}

@article{Burgess:2010dd,
    author = "Burgess, C. P. and Holman, R. and Leblond, L. and Shandera, S.",
    title = "{Breakdown of Semiclassical Methods in de Sitter Space}",
    eprint = "1005.3551",
    archivePrefix = "arXiv",
    primaryClass = "hep-th",
    doi = "10.1088/1475-7516/2010/10/017",
    journal = "JCAP",
    volume = "10",
    pages = "017",
    year = "2010"
}

@article{Glauber:1963tx,
    author = "Glauber, Roy J.",
    title = "{Coherent and incoherent states of the radiation field}",
    doi = "10.1103/PhysRev.131.2766",
    journal = "Phys. Rev.",
    volume = "131",
    pages = "2766--2788",
    year = "1963"
}

@article{Kibble:1965zza,
    author = "Kibble, T. W. B.",
    title = "{Frequency Shift in High-Intensity Compton Scattering}",
    doi = "10.1103/PhysRev.138.B740",
    journal = "Phys. Rev.",
    volume = "138",
    pages = "B740--B753",
    year = "1965"
}

@article{Zhang:1990fy,
    author = "Zhang, Wei-Min and Feng, Da Hsuan and Gilmore, Robert",
    title = "{Coherent States: Theory and Some Applications}",
    doi = "10.1103/RevModPhys.62.867",
    journal = "Rev. Mod. Phys.",
    volume = "62",
    pages = "867--927",
    year = "1990"
}

@incollection{Zhang:1999is,
    author        = {Zhang, Wei-Min},
    title         = {Coherent States in Field Theory},
    booktitle     = {Quantum Field Theory: A Twentieth Century Profile},
    editor        = {Mitra, Asoke N.},
    publisher     = {Hindustan Book Agency and Indian National Science Academy},
    address       = {New Delhi, India},
    year          = {2000},
    pages         = {297--323},
    eprint        = {hep-th/9908117},
    archivePrefix = {arXiv}
}

@article{Dvali:2024dzf,
    author = "Dvali, Gia",
    title = "{A string theoretic derivation of gibbons-hawking entropy}",
    eprint = "2407.01510",
    archivePrefix = "arXiv",
    primaryClass = "hep-th",
    doi = "10.1007/s10714-025-03446-6",
    journal = "Gen. Rel. Grav.",
    volume = "57",
    number = "8",
    pages = "118",
    year = "2025"
}

@article{Braglia:2025cee,
    author = "Braglia, Matteo and Pinol, Lucas",
    title = "{One-loop renormalization of the effective field theory of inflationary fluctuations from gravitational interactions}",
    eprint = "2504.07926",
    archivePrefix = "arXiv",
    primaryClass = "astro-ph.CO",
    doi = "10.1103/f6q6-5jxb",
    journal = "Phys. Rev. D",
    volume = "113",
    number = "6",
    pages = "063513",
    year = "2026"
}

@article{Fumagalli:2023zzl,
    author = "Fumagalli, Jacopo",
    title = "{Absence of one-loop effects on large scales from small scales in non-slow-roll dynamics}",
    eprint = "2305.19263",
    archivePrefix = "arXiv",
    primaryClass = "astro-ph.CO",
    doi = "10.1007/JHEP05(2025)162",
    journal = "JHEP",
    volume = "05",
    pages = "162",
    year = "2025"
}

@article{Fumagalli:2024jzz,
    author = "Fumagalli, Jacopo",
    title = "{Absence of one-loop effects on large scales from small scales in non-slow-roll dynamics. Part 2. Quartic interactions and consistency relations}",
    eprint = "2408.08296",
    archivePrefix = "arXiv",
    primaryClass = "astro-ph.CO",
    doi = "10.1007/JHEP01(2025)108",
    journal = "JHEP",
    volume = "01",
    pages = "108",
    year = "2025"
}

@article{Janssen:2008dw,
    author = "Janssen, Tomas and Prokopec, Tomislav",
    title = "{The Graviton one-loop effective action in cosmological space-times with constant deceleration}",
    eprint = "0807.0447",
    archivePrefix = "arXiv",
    primaryClass = "gr-qc",
    reportNumber = "ITP-UU-08-38, SPIN-08-29",
    doi = "10.1016/j.aop.2009.09.003",
    journal = "Annals Phys.",
    volume = "325",
    pages = "948--968",
    year = "2010"
}

@article{Caravano:2024moy,
    author = "Caravano, Angelo and Franciolini, Gabriele and Renaux-Petel, S{\'e}bastien",
    title = "{Ultraslow-roll inflation on the lattice: Backreaction and nonlinear effects}",
    eprint = "2410.23942",
    archivePrefix = "arXiv",
    primaryClass = "astro-ph.CO",
    reportNumber = "CERN-TH-2024-181",
    doi = "10.1103/PhysRevD.111.063518",
    journal = "Phys. Rev. D",
    volume = "111",
    number = "6",
    pages = "063518",
    year = "2025"
}

@article{Fang:2025vhi,
    author = "Fang, Cheng-Jun and Lyu, Zhen-Hong and Chen, Chao and Guo, Zong-Kuan",
    title = "{Incorporating backreaction in one-loop corrections in ultraslow-roll inflation}",
    eprint = "2502.09555",
    archivePrefix = "arXiv",
    primaryClass = "gr-qc",
    doi = "10.1103/nkrq-3d39",
    journal = "Phys. Rev. D",
    volume = "112",
    number = "2",
    pages = "023547",
    year = "2025"
}

@article{Inomata:2025pqa,
    author = "Inomata, Keisuke",
    title = "{Role of the counterterms in the conservation of superhorizon curvature perturbations at one loop}",
    eprint = "2502.12112",
    archivePrefix = "arXiv",
    primaryClass = "astro-ph.CO",
    doi = "10.1103/r8bh-s48f",
    journal = "Phys. Rev. D",
    volume = "111",
    number = "12",
    pages = "123517",
    year = "2025"
}

@article{Cintia:2026qds,
    author = "Cintia, Giordano",
    title = "{Gravitational Backreaction in de Sitter: A Canonical ADM Approach}",
    eprint = "2609.03008",
    archivePrefix = "arXiv",
    primaryClass = "hep-th",
    month = "9",
    year = "2026"
}

@article{Chen:2017ryl,
    author = "Chen, Xingang and Wang, Yi and Xianyu, Zhong-Zhi",
    title = "{Schwinger-Keldysh Diagrammatics for Primordial Perturbations}",
    eprint = "1703.10166",
    archivePrefix = "arXiv",
    primaryClass = "hep-th",
    doi = "10.1088/1475-7516/2017/12/006",
    journal = "JCAP",
    volume = "12",
    pages = "006",
    year = "2017"
}

@article{Adshead:2008gk,
    author = "Adshead, Peter and Easther, Richard and Lim, Eugene A.",
    title = "{Cosmology With Many Light Scalar Fields: Stochastic Inflation and Loop Corrections}",
    eprint = "0809.4008",
    archivePrefix = "arXiv",
    primaryClass = "hep-th",
    doi = "10.1103/PhysRevD.79.063504",
    journal = "Phys. Rev. D",
    volume = "79",
    pages = "063504",
    year = "2009"
}

@article{Ballesteros:2024cef,
    author = "Ballesteros, Guillermo and Gamb{\'\i}n Egea, Jes{\'u}s and Riccardi, Flavio",
    title = "{Finite parts of inflationary loops}",
    eprint = "2411.19674",
    archivePrefix = "arXiv",
    primaryClass = "hep-th",
    reportNumber = "IFT UAM-CSIC 24-168",
    doi = "10.1007/JHEP06(2025)098",
    journal = "JHEP",
    volume = "06",
    pages = "098",
    year = "2025"
}

@article{Kitamoto:2012zp,
    author = "Kitamoto, Hiroyuki and Kitazawa, Yoshihisa",
    title = "{Scheme dependence of quantum gravity on de Sitter background}",
    eprint = "1211.3878",
    archivePrefix = "arXiv",
    primaryClass = "hep-th",
    reportNumber = "KEK-TH-1591",
    doi = "10.1016/j.nuclphysb.2013.04.019",
    journal = "Nucl. Phys. B",
    volume = "873",
    pages = "325--342",
    year = "2013"
}

@article{Braglia:2026fzp,
    author = "Braglia, Matteo and Franciolini, Gabriele and Ijaz, Nadir and Peloso, Marco",
    title = "{Mean-Field Backreaction in Single-Field Inflation}",
    eprint = "2610.26669",
    archivePrefix = "arXiv",
    primaryClass = "astro-ph.CO",
    reportNumber = "CERN-TH-2026-239",
    month = "10",
    year = "2026"
}

@article{Caravano:2024tlp,
    author = "Caravano, Angelo and Inomata, Keisuke and Renaux-Petel, S{\'e}bastien",
    title = "{Inflationary Butterfly Effect: Nonperturbative Dynamics from Small-Scale Features}",
    eprint = "2403.12811",
    archivePrefix = "arXiv",
    primaryClass = "astro-ph.CO",
    doi = "10.1103/PhysRevLett.133.151001",
    journal = "Phys. Rev. Lett.",
    volume = "133",
    number = "15",
    pages = "151001",
    year = "2024"
}

@article{Caravano:2022epk,
    author = "Caravano, Angelo and Komatsu, Eiichiro and Lozanov, Kaloian D. and Weller, Jochen",
    title = "{Lattice simulations of axion-U(1) inflation}",
    eprint = "2204.12874",
    archivePrefix = "arXiv",
    primaryClass = "astro-ph.CO",
    doi = "10.1103/PhysRevD.108.043504",
    journal = "Phys. Rev. D",
    volume = "108",
    number = "4",
    pages = "043504",
    year = "2023"
}

@article{Cheng:2021lif,
    author = "Cheng, Shu-Lin and Lee, Da-Shin and Ng, Kin-Wang",
    title = "{Power spectrum of primordial perturbations during ultra-slow-roll inflation with back reaction effects}",
    eprint = "2106.09275",
    archivePrefix = "arXiv",
    primaryClass = "astro-ph.CO",
    doi = "10.1016/j.physletb.2022.136956",
    journal = "Phys. Lett. B",
    volume = "827",
    pages = "136956",
    year = "2022"
}

@article{Anber:2009ua,
    author = "Anber, Mohamed M. and Sorbo, Lorenzo",
    title = "{Naturally inflating on steep potentials through electromagnetic dissipation}",
    eprint = "0908.4089",
    archivePrefix = "arXiv",
    primaryClass = "hep-th",
    doi = "10.1103/PhysRevD.81.043534",
    journal = "Phys. Rev. D",
    volume = "81",
    pages = "043534",
    year = "2010"
}

@article{Barnaby:2011qe,
    author = "Barnaby, Neil and Pajer, Enrico and Peloso, Marco",
    title = "{Gauge Field Production in Axion Inflation: Consequences for Monodromy, non-Gaussianity in the CMB, and Gravitational Waves at Interferometers}",
    eprint = "1110.3327",
    archivePrefix = "arXiv",
    primaryClass = "astro-ph.CO",
    reportNumber = "UMN-TH-3017-11",
    doi = "10.1103/PhysRevD.85.023525",
    journal = "Phys. Rev. D",
    volume = "85",
    pages = "023525",
    year = "2012"
}

\end{document}